\documentclass[11pt]{article}
\pdfoutput=1
\usepackage[utf8]{inputenc}
\usepackage[numbers,sort&compress]{natbib}
\usepackage{hyperref}
\usepackage[margin=2.5cm]{geometry}
\usepackage{tocloft}
\usepackage[skip=0.2cm, indent=0pt]{parskip}
\usepackage{amsmath,amssymb,mathtools,amsthm,latexsym,amsxtra}
\usepackage{bm,bbm,dsfont,mathrsfs}
\usepackage{tensor}
\usepackage{stackrel}
\usepackage{youngtab}
\usepackage{simplewick}
\usepackage{slashed}
\usepackage{braket}
\usepackage{mathtools}
\usepackage{frcursive}
\usepackage{relsize}
\usepackage{dsfont}

\usepackage{graphicx,epsfig,epstopdf,psfrag}
\usepackage{tikz,pgfplots}
\usetikzlibrary{intersections,pgfplots.fillbetween,decorations.pathmorphing}
\pgfplotsset{compat=1.18}

\usepackage{array,booktabs,multirow,tablefootnote}

\usepackage{subcaption}

\usepackage[nosort]{cite}

\usepackage{xcolor}
\usepackage[normalem]{ulem} % avoid collision with jheppub's caption
\usepackage{soul}
\setstcolor{red}
\usepackage{cancel}
\usepackage{scalerel}
\usepackage{makeidx}
\usepackage{appendix}
\usepackage{float}
\usepackage{verbatim}
\usepackage{url}

\DeclareUnicodeCharacter{2212}{-}

\hypersetup{
    colorlinks,
    citecolor=blue,
    filecolor=blue,
    linkcolor=blue,
    urlcolor=blue
}
\usepackage{cleveref}

\usepackage{pgfornament,multicol}

\def\e{{\epsilon}}

\newcommand{\bi}{\begin{itemize}}
\newcommand{\ei}{\end{itemize}}
\newcommand{\bea}{\begin{eqnarray}}
\newcommand{\eea}{\end{eqnarray}}
\newcommand{\be}{\begin{equation}}
\newcommand{\ee}{\end{equation}}
\newcommand{\dd}{\text{d}}

\newcommand{\cA}{\mathcal{A}}
\newcommand{\cB}{\mathcal{B}}
\newcommand{\cC}{\mathcal{C}}

\newcommand{\cF}{\mathcal{F}}
\newcommand{\cG}{\mathcal{G}}

\newcommand{\cM}{\mathcal{M}}

\newcommand{\cN}{\mathcal{N}}
\newcommand{\cO}{\mathcal{O}}

\newcommand{\cQ}{\mathcal{Q}}
\newcommand{\cR}{\mathcal{R}}

\newcommand{\cT}{\mathcal{T}}

\newcommand{\tn}[1]{\textnormal{#1}}

\newcommand{\g}{v}

\def\XXint#1#2#3{{\setbox0=\hbox{$#1{#2#3}{\int}$}
     \vcenter{\hbox{$#2#3$}}\kern-.5\wd0}}

\def\={\, = \,}

\makeatletter
\DeclareRobustCommand{\cev}[1]{%
  \mathpalette\do@cev{#1}%
}
\newcommand{\do@cev}[2]{%
  \fix@cev{#1}{+}%
  \reflectbox{$\m@th#1\vec{\reflectbox{$\fix@cev{#1}{-}\m@th#1#2\fix@cev{#1}{+}$}}$}%
  \fix@cev{#1}{-}%
}
\newcommand{\fix@cev}[2]{%
  \ifx#1\displaystyle
    \mkern#23mu
  \else
    \ifx#1\textstyle
      \mkern#23mu
    \else
      \ifx#1\scriptstyle
        \mkern#22mu
      \else
        \mkern#22mu
      \fi
    \fi
  \fi
}
\makeatother

\numberwithin{equation}{section}
\allowdisplaybreaks
\makeatletter
\AddToHook{cmd/appendix/before}{\def\cref@section@alias{appendix}\def\cref@subsection@alias{appendix}}
\makeatother

\begin{document}

\pagenumbering{Alph}
\begin{titlepage}
\thispagestyle{empty}

\begin{flushright}
% Optional preprint number
\end{flushright}

\vskip3cm

\begin{center}

{\Huge \textsc \bf A non-perturbative cosmological collider}

\vskip1cm

\begin{center}

Tarek Anous,\footnote{t.anous@qmul.ac.uk} %\\[0.3cm] 
Johnny Gleeson,\footnote{j.b.gleeson@qmul.ac.uk} 
Priyadarshi Paul,\footnote{priyadarshi.paul@qmul.ac.uk}
and Alan Rios Fukelman\footnote{a.riosfukelman@qmul.ac.uk}

\end{center}

\vskip0.3cm

{\small \it
School of Mathematical Sciences, Queen Mary University of London,
Mile End Road \\ London E1 4NS, United Kingdom
}

\end{center}

\vskip1cm

\begin{abstract}

\noindent 
%We study the imprint left by integrating out massive degrees of freedom on massless cosmological fluctuations. We do so in an interacting solvable theory consisting of a neutral fermion coupled to the Schwinger model through a current-current interaction. Although massless at the free theory point, a gap proportional to the coupling is generated quantum mechanically. Tuning this gap allows us to integrate out fields both in the Complementary and Principal Series. We obtain exact two- and four-point functions of the neutral fermion and analyze its late time expansion which allow us to identify the distinctive oscillatory cosmological collider signature even at the two-point function. Finally, we show that light fields leave an imprint on the cosmological fluctuations that has polynomial decay. Thus making a measurement of such signal not as hopeless as in flat-space.  

We consider a massless fermion coupled to the Schwinger model via a quartic current-current interaction on a fixed de Sitter background. After computing the exact generating functional of massless fermion correlations, we employ it to compute the two and four point functions non-perturbatively. We study these at late times and contrast their behavior with that of flat space. Whereas in flat space the imprint of the gapped Schwinger theory drops off exponentially, in de Sitter we have polynomial decay as dictated by the de Sitter symmetries. Hence, what in the flat space theory would be considered irrelevant operators leave important imprints at long distances in two- and four-point CMB correlation functions of these fermions.

\end{abstract}

\end{titlepage}

\pagenumbering{arabic}
\tableofcontents

%%%%%%%%%%%%%%%%%%%%%%%%%%%%%%%%%%%%%%%%%%%%%%%%%%%%%%%%%%%%%%%%%
\section{Introduction}
%%%%%%%%%%%%%%%%%%%%%%%%%%%%%%%%%%%%%%%%%%%%%%%%%%%%%%%%%%%%%%%%%
It would perhaps be premature to declare the past decade as the golden era for de Sitter quantum field theory, but here we are, with new methods and insights seemingly appearing by the day \citep{Anninos:2014lwa,LopezNacir:2016gzi,Arkani-Hamed:2017fdk,Arkani-Hamed:2018kmz,Gorbenko:2019rza,Sleight:2020obc,DiPietro:2021sjt,Pethybridge:2021rwf,Hogervorst:2021uvp,Sleight:2021plv,Anninos:2023lin,DiPietro:2023inn,Chakraborty:2023eoq,Schaub:2023scu,Anninos:2024fty,SalehiVaziri:2024joi,Loparco:2024ibp,Farnsworth:2024yeh,Cacciatori:2024zrv,Chahal:2025hdd,Nowinski:2025cvw,Anous:2025zoe,Betzios:2025eev,Chowdhury:2025ohm,Letsios:2025pqo,Aguilera-Damia:2026dbk,Galati:2026btt,Betzios:2026btz,Botshekananfard:2026cez,Letsios:2026ypo,Smith:2026dae,Baracco:2026ljd,Bianchi:2026ecv,Arundine:2026fbr}. What was once considered an unyielding theoretical physics problem is finally giving way to our constant attempts to understand it. Yet, despite all of these advances, we are still missing an organizing principle that could tie our understanding together, in the spirit of the renormalization group. How does constituent matter reorganize itself as we probe larger and larger distance scales in a cosmological spacetime like de Sitter?

This question is particularly difficult because de Sitter space is time dependent and has compact spacial slices. We thus have neither energy nor momentum conservation. Moreover, geodesic observers have no access beyond their own static patch, which poses an issue when trying to precisely define ``long distance'' physics. However, in QFT our coupling constants are often dimensionful, and new scales can be dynamically  generated, so it is natural to ask what happens when we look at distance scales larger than the dimensionful QFT quantities, while also being order one compared with the de Sitter scale $\ell$.

In this paper we will take a stab at this problem by considering certain exactly solvable QFTs on dS$_2$. Being exactly solvable means that we can test intuition from perturbation theory in a precise way, and learn what information can be gleaned from long-distance physics. Our only demand of our models will be that a light (massless) degree of freedom be coupled to a heavy degree of freedom, and that we be able to compute correlation functions of the light operators to our heart's content. 

We will approach the problem by first working in Euclidean signature on the two-sphere $S^2$. Correlation functions on the $S^2$, upon analytic continuation, compute expectation values in the unique de Sitter invariant state (see \citep{Aguilera-Damia:2026dbk} for a new take on this issue). 

On the $S^2$ we will study what we call the $\eta$-$\Psi$ model, and present its exact generating functional (computed in \cref{app:SchThirgenfunc}). We then use this generating functional to compute two- and four-point functions of the massless field to non-perturbative order in all coupling constants. We analyze these correlation functions and compare these results with flat space expectations. We also compare these exact correlation functions with their analogs obtained in perturbation theory.  

In \cref{app:genfunc}, we present the exact generating functionals and non-perturbative two- and four-point functions in two other models (the Thirring model and the $\eta$-$\Psi$ model deformed by a four-fermi interaction), but leave the analysis of these correlation functions for future work.

%%%%%%%%%%%%%%%%%%%%%%%%%%%%%%%%%%%%%%%%%%%%%%%%%%%%%%%%%%%%%%%%%
\section{The \texorpdfstring{$\eta$-$\Psi$}{etapsi} model}
%%%%%%%%%%%%%%%%%%%%%%%%%%%%%%%%%%%%%%%%%%%%%%%%%%%%%%%%%%%%%%%%%
The model we will consider consists of a neutral Dirac fermion $\eta(\mathbf{x})$ interacting with a charged Dirac fermion $\Psi(\mathbf{x})$. The two fermions will be coupled via a quartic $J_\Psi\cdot J_\eta$ interaction, where $J^\mu$ refers to each fermion's $U(1)_V$ current, and whereby, by charge, we are referring to how each of these fermions couples to the dynamical Maxwell field $A_\mu$. We will take our spacetime to be two-dimensional de Sitter space dS$_2$, or in Euclidean signature, the two-sphere $S^2$.  In short we are describing the following Euclidean action:
\begin{equation}
    S_{\rm f} = \int_{S^2} \textnormal{d}^2 x \sqrt{g} \left[\bar{\Psi}\gamma^\mu \left(\nabla_\mu + i A_\mu \right)\Psi + \frac{1}{4q^2}F_{\mu \nu} F^{\mu \nu} + \bar{\eta} \slashed{\nabla} \eta + \frac{\lambda}{2} \left(\bar{\eta}\gamma^\mu \eta \right)\left( \bar{\Psi} \gamma_\mu \Psi\right) \right]~.\label{eq:fermaction}
\end{equation}
The astute reader will recognize that, without the neutral fermion $\eta$, the above action is that of the Schwinger model on $S^2$ \citep{Jayewardena:1988td,Anninos:2024fty,Smith:2026dae,Aguilera-Damia:2026dbk}. In \cref{ap:addedthirringint} we solve this model with an additional quartic self-coupling for the $\eta$ fermion. 

We are inclined to consider the above model because of the fact that the linear potential created by the electric field between the $\Psi$ and $\bar\Psi$ fermions induces a mass gap, both for $\Psi$ and for the photon. Thus, although there is no mass term in the above action, one is generated quantum mechanically and is proportional to the gauge coupling $q$ \citep{Schwinger:1962tp}. 

This model is  interesting because the $J_\Psi \cdot J_\eta $ coupling is integrable, and hence we can compute correlation functions of the $\eta$ field nonperturbatively in both couplings $\lambda$ and $q$. This gives us a window previously unforeseen in the realm of cosmological correlators, we can ask on what scales can we ignore the massive physics? In flat space this scale is set by the dynamically-generated mass scale, but in the time-dependent setting of de Sitter, we need to verify this precisely.

As we will be employing various coordinates on the sphere and/or de Sitter throught this paper, we have created \cref{ap:Geometry}, which contains all of our geometry conventions. 

%%%%%%%%%%%%%%%%%%%%%%%%%%%%%%%%%%%%%%%%%%%%%%%%%%%%%%%%%%%%%%%%%
\subsection{A brief interlude through flat space}
%%%%%%%%%%%%%%%%%%%%%%%%%%%%%%%%%%%%%%%%%%%%%%%%%%%%%%%%%%%%%%%%%

Before analyzing the consequences of \eqref{eq:fermaction} in de Sitter, it will be instructive to analyze the flat space version of this model. Since we are mainly interested in the long distance physics of the $\eta$ field, we will bosonize the $\Psi$ field, as this will yield more manageable expressions \citep{Coleman:1974bu,Mandelstam:1976tq}. This proceeds by expressing $\Psi$'s  $U(1)_V$ and $U(1)_A$ currents in terms of a single compact scalar $B\cong B+2\pi$: 
\begin{equation}\label{jB}
\bar{\Psi}\gamma^\mu \Psi\rightarrow-\frac{1}{2\pi}\epsilon^{\mu\nu}\partial_\nu B~, \qquad \bar{\Psi}\gamma^\mu\gamma_* \Psi\rightarrow -\frac{i}{2\pi}\partial^\mu B~,
\qquad \bar{\Psi} \gamma^\mu\nabla_\mu  \Psi\rightarrow\frac{1}{8\pi}\partial_\mu \,B\partial^\mu B~.
\end{equation}
Applying this replacement rule to \eqref{eq:fermaction} we find the following bosonized action:
\begin{equation}
    S_{\rm b} = \int_{S^2} \textnormal{d}^2 x \sqrt{g} \left[\frac{1}{8\pi} \partial_\mu B \partial^\mu B + \frac{1}{4q^2} F_{\mu \nu}F^{\mu \nu}  - \frac{i }{4\pi} B \epsilon^{\mu \nu} F_{\mu \nu} +\bar{\eta}\, \gamma^\mu \left( \nabla_\mu - \frac{\g}{2} \epsilon_{\mu \nu} \partial^\nu B\right)\eta\right]~,\label{eq:boseaction}
\end{equation}
where $\g\equiv \frac{\lambda}{2\pi}$ is the new parametrization of the coupling. Since this action is covariant, the metric can just as easily be taken to be that of flat $\mathbb{R}^2$. In the bosonized picture, the quartic fermion vertex is replaced by a derivative cubic vertex between two $\eta$'s and a $B$. In two dimensions, the field strength only has one independent component, the electric field: 
\begin{equation}
    E(\mathbf{x})\equiv \frac{1}{2}\epsilon^{\mu\nu}F_{\mu\nu} \, ,
\end{equation}
in terms of which the action (now expressed in flat space) is: 
\begin{equation}
    S_{\rm b} = \int_{\mathbb{R}^2} \textnormal{d}^2 x  \left[\frac{1}{8\pi}\left( \partial_\mu B \partial^\mu B+\frac{q^2}{\pi}B^2\right) + \frac{1}{2q^2} \left(E-\frac{iq^2}{2\pi}B\right)^2 +\bar{\eta}\, \gamma^\mu \left( \partial_\mu - \frac{\g}{2} \epsilon_{\mu \nu} \partial^\nu B\right)\eta\right]~,\label{eq:boseactionflat}
\end{equation}
and we see that, if we integrate out $E$, we do so at the expense of generating a mass for $B$, $m_B= \frac{q}{\sqrt{\pi}}$.\footnote{This is not the full story, the $B$ field is compact, and a mass term does not respect the shift symmetry $B\cong B+2\pi$, but for the purposes of this section we will ignore this subtlety. When we derive the full generating functional on the $S^2$, we will properly deal with this issue.} Let us now consider the first non-trivial correction to the two-point function of the $\eta$ field. This contribution comes from the following diagram
\begin{equation}
\begin{gathered}\includegraphics[height=3.25cm]{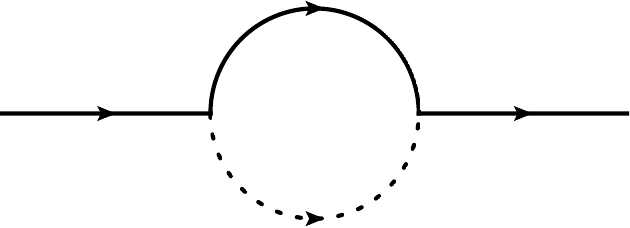}\put(-255,28){{\Large $\bar{\eta}$}}\put(-10,28){{\Large ${\eta}$}}\put(-220,55){{\Large ${{p}}$}}\put(-50,55){{\Large ${{p}}$}}\put(-132,9){{\Large ${{k}}$}}\put(-145,95){{\Large ${{p}}-{{k}}$}}\put(-170,45){{ $V\left({-{k}}\right)$}}\put(-180,65){{\Large ${\eta}$}}\put(-85,65){{\Large ${\bar\eta}$}}\put(-118,45){{ $V\left({{k}}\right)$}}\end{gathered}~,\label{eq:oneloop}
\end{equation}
where the dotted line represents a $B$ exchange and at each vertex we impose the rule: 
\begin{equation}
    V(k)\equiv\frac{i\g}{2}\slashed{\widetilde{k}}~, \qquad \widetilde{k}_\mu\equiv \epsilon_{\mu\nu}k^\nu.
\end{equation}
and where ${k^\mu}$ is the momentum of the incoming $B$ particle. To second order in the coupling $\g$, the $\eta$ two-point function in momentum space is computed as follows: 
\begin{equation}
    \left\langle\bar\eta(p)\eta(-p)\right\rangle=S(p)+S(p)\cdot\Sigma(p)\cdot S(p)+\dots~,
\end{equation}
where $S(p)$ is the free-fermion propagator and $\Sigma(p)$ is the self-energy diagram drawn above:
\begin{equation}
    S(p)\equiv-i\frac{\slashed{p}}{p^2}~, \qquad \Sigma(p)=i\pi\g^2\int\frac{\textnormal{d}^2k}{(2\pi)^2}\frac{\slashed{\widetilde{k}}\left(\slashed{p}-\slashed{k}\right)\slashed{\widetilde{k}}}{\left(k^2+m_B^2\right)(p-k)^2}~,\label{eq:flatspaceselfenergy}
\end{equation}
and where we have used that the $B$ propagator is: 
\begin{equation}
    G_B(k)=\frac{4\pi}{k^2+m_B^2}~.
\end{equation}
It is now a textbook exercise to compute the above one-loop momentum integral, so we will be brief on the details in order to move quickly to the de Sitter case. Of course we must pick a regularization scheme, which corresponds to a wavefunction renormalization of the $\eta$ field. What concerns us is the position space dependence of this correlator which we find to be: 
\begin{equation}
\left\langle\bar\eta(\mathbf{x})\eta(\mathbf{y})\right\rangle=S(\mathbf{x},\mathbf{y})\left\lbrace1+\frac{\g^2}{2}\left[K_0\left(m_B|\mathbf{x}-\mathbf{y}|\right)+C\right]+\dots\right\rbrace \, ,\label{eq:flatspace_correction}
\end{equation}
where $C$ is a scheme-dependent constant and $S(\mathbf{x},\mathbf{y})$ is the free fermion two-point function in position space and we are suppressing spinor indices. Now we get to the punchline: At distances much larger than $1/m_B$, which is the UV-cutoff scale of this theory, this correction becomes invisible. The Bessel function $K_0$ decays exponentially and, up to the aforementioned wavefunction renormalization, the two-point function remains that of the free theory. 

We can understand this in a different way as follows. Let us now consider integrating out the $B$ field at tree level, which induces a coupling that can be deduced from the following diagram
\begin{equation}
\begin{gathered}\includegraphics[height=3.35cm]{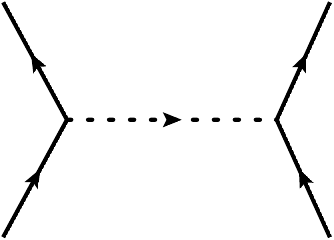}\put(-150,45){{$V\left(-{{k}}\right)$}}\put(-20,45){{ $V\left({{k}}\right)$}}\put(-68,31){{\Large ${{k}}$}}\put(-145,10){{\Large ${{p_1}}$}}\put(-115,10){{\Large $\bar\eta$}}\put(2,10){{\Large ${{p_2}}$}}\put(-24,10){{\Large $\bar\eta$}}\put(2,82){{\Large ${{p_2}}$}}\put(-175,82){{\Large ${{p_1}-k}$}}\put(-115,82){{\Large $\eta$}}\put(2,10){{\Large ${{p_2-k}}$}}\put(-24,82){{\Large $\eta$}}\end{gathered}~ \quad .
\end{equation}
At this order, our effective action is of the form $S_{\rm eff}=S_{\rm free}+S_{\rm int}$ where
\begin{align}
S_{\rm int }[\eta]&=\frac{\g^2}{8}\int\textnormal{d}^2x\,\textnormal{d}^2y \left(\epsilon_{\rho\mu}\partial^\rho\,\bar{\eta}(\mathbf{x})\gamma^\mu\eta(\mathbf{x})\right)G_B(\mathbf{x}-\mathbf{y})\left(\epsilon_{\sigma\nu}\partial^\sigma\,\bar{\eta}(\mathbf{y})\gamma^\nu\eta(\mathbf{y})\right)\nonumber\\&=-\frac{\pi\g^2}{2}\int\prod_{i=1,2}\frac{\textnormal{d}^2 p_i}{(2\pi)^2}\int\frac{\textnormal{d}^2 k}{(2\pi)^2} \epsilon_{\rho\mu}\epsilon_{\sigma\nu}k^\rho k^\sigma\frac{\bar{\eta}(p_1)\gamma^\mu\eta(p_1-k)\bar{\eta}(p_2-k)\gamma^\nu\eta(p_2)}{k^2+m_B^2}\label{eq:effectiveaction_integratedeout}
\end{align}
where the act of integrating out $B$ has produced a nonlocal four-point coupling. This nonlocal action can be used to derive the $\mathcal{O}\left(\g^2\right)$ correction to the two-point function, and we would find the exact same correction as in \eqref{eq:flatspace_correction}. So to speak, the self-energy diagram derived from the above non-local effective action would give rise to the same momentum integral that we needed to compute in \eqref{eq:flatspaceselfenergy}, as we hope is evident.

But integrating out the $B$ field has a different practical meaning. Usually when we do so, we are committing to looking at distance scales much longer than the compton wavelength of the $B$ particle. This means we should work in an expansion of \eqref{eq:effectiveaction_integratedeout} where $m_B^2\gg k^2$, which, in the effective action produces a tower of terms:
\begin{multline}
S_{\rm int }[\eta]=-\frac{\pi\g^2}{2m_B^2}\int\prod_{i=1,2}\frac{\textnormal{d}^2 p_i}{(2\pi)^2}\int\frac{\textnormal{d}^2 k}{(2\pi)^2} \epsilon_{\rho\mu}\epsilon_{\sigma\nu}k^\rho k^\sigma \bar{\eta}(p_1)\gamma^\mu\eta(p_1-k)\bar{\eta}(p_2-k)\gamma^\nu\eta(p_2)\\\times\left(1-\frac{k^2}{m_B^2}+\frac{k^4}{m_B^4}+\dots\right)~.\label{eq:derivativeexpansion}
\end{multline}
Here we see the infinite tower of local irrelevant operators arising as a derivative expansion in powers of $m_B^{-2}$. From the perspective of the derivative expansion \eqref{eq:derivativeexpansion} the correction \eqref{eq:flatspace_correction} is unattainable. Each order in the $1/m_B^2$ expansion generates a contact correction to the two-point function, rather than a decaying exponential. This is again not surprising, since taking $m_B\to\infty$ in the Bessel function renders it ultra-local. 

What we have just described should be familiar to anyone who has studied the four-fermi theory as the low energy limit of W-boson exchanges, but it is good to refresh ourselves on the details of these derivations as we compare with the results in de Sitter, which we now move to. 

%%%%%%%%%%%%%%%%%%%%%%%%%%%%%%%%%%%%%%%%%%%%%%%%%%%%%%%%%%%%%%%%%
\subsection{Exact generating functional}
%%%%%%%%%%%%%%%%%%%%%%%%%%%%%%%%%%%%%%%%%%%%%%%%%%%%%%%%%%%%%%%%%
We can now ask if the long-distance intuition derived in the flat space model extends to other curved spacetimes, so we now pass to the analysis on the $S^2$. The $\eta$-$\Psi$ model is integrable on any background, but we will study it on the $S^2$ in order to extract de Sitter physics. We would like to know how much information about the the massive field $\Psi$ (or $B$ in the bosonized picture \eqref{eq:boseaction}) survives in the long-distance correlators of the massless fermion $\eta$. 
   
The main object we will use to compute the correlators of interest is $W\left[\bar\theta,\theta\right]$, the generating functional of connected $\eta$ correlation functions: 
\begin{equation}
    e^{W\left[\bar{\theta},\theta \right]} = \int \frac{D \bar{\eta} D{\eta} D B D A}{\tn{vol }\cG} e^{-S_{\rm b}}  e^{\int_{S^2}\dd^2 x \sqrt{g}\left({\bar{\theta}}\eta + \bar{\eta}{\theta}\right)} \, .\label{eq:generating functional}
\end{equation}
This object allows us to determine any correlation function of the $\eta$ fields via the following handy formula: 
\begin{multline}
\left.\frac{\delta}{\delta\theta_{\alpha_1}(\mathbf{x}_1)}\dots\frac{\delta}{\delta\theta_{\alpha_n}(\mathbf{x}_n)}\frac{\delta}{\delta\bar{\theta}^{\beta_1}(\mathbf{y}_1)}\dots\frac{\delta}{\delta\bar{\theta}^{\beta_m}(\mathbf{y}_m)}W\left[\bar\theta,\theta\right]\right\rvert_{\bar\theta,\theta=0}\\=(-1)^{\frac{(n+m)^2+n-m}{2}}\left\langle\eta_{\beta_m}(\mathbf{y}_m)\dots\eta_{\beta_1}(\mathbf{y}_1)\bar\eta^{\alpha_n}(\mathbf{x}_n)\dots\bar\eta^{\alpha_1}(\mathbf{x}_1)\right\rangle_c\label{eq:connectedcorrelators}
\end{multline}
where the $c$ subscript denotes that the correlator is fully connected. 
We will relegate the derivation of the generating functional to \cref{app:SchThirgenfunc}, which we invite the interested reader to consult for details. Here we simply quote the final result: 
\begin{equation}
    e^{W\left[\bar{\theta},\theta \right]} =\int D B'  e^{-\int_{S^2} \dd^2 x \sqrt{g} \left[ \frac{1-\g^2}{8\pi}  B'\left(-\nabla^2+\frac{q^2}{\pi\left(1-\g^2\right)}\right) B'  \right]+\int_{S^2\times S^2}\dd^2 x\,\dd^2 y \sqrt{g_x}\sqrt{g_y}{\bar{\theta}}(\mathbf{x})\cT(\mathbf{x},\mathbf{y}){\theta}(\mathbf{y})} \, ~.\label{eq:genfuncfinal}
\end{equation}
To arrive at \eqref{eq:genfuncfinal} we have integrated out the $\eta$ fermions, the gauge field $A_\mu$ as well as the compact zero-mode of $B(\mathbf{x})$. What remains is a functional integral over $B'(\mathbf{x})$ (see \eqref{eq:Bprimedef}), which is a field with its zero-mode subtracted, and is hence not locally defined. We will explain how to deal with this in due course. 

An important point that we can glean from \eqref{eq:genfuncfinal} is that we need $\g\in(-1,1)$ in order to have a Gaussian-suppressed Euclidean path-integral for the remaining $B'$-field. We will not go beyond this limit and our strong-coupling limit will then be to take $|\g| \to 1$.

The generating functional in \eqref{eq:genfuncfinal} depends on $\cT(\mathbf{x},\mathbf{y})$, defined as: 
\begin{equation}
    \cT(\mathbf{x},\mathbf{y})\equiv \sum_{\sigma=\pm} e^{i\sigma\frac{\g}{2}\left(B'(\mathbf{x})-B'(\mathbf{y})\right)}P_{-\sigma}\cdot S(\mathbf{x},\mathbf{y})\cdot P_{\sigma}~.
\end{equation}
which retains a dependence on the $B'$ field. The $B'$ vertex operators hidden in the definition of $\cT$ are the last remaining impediments preventing us from evaluating the final functional integral over $B'$ in the generating functional. However, this will not stop us from evaluating individual correlators, as we will see. 
In this expression, the $P_\pm \equiv \frac{1\pm\gamma_*}{2}$ are chiral projection matrices and $S(\mathbf{x},\mathbf{y})$ is a free Dirac propagator, satisfying: 
\begin{equation}
\slashed\nabla_{\mathbf{x}}S(\mathbf{x},\mathbf{y})=\frac{\delta(\mathbf{x}-\mathbf{y})}{\sqrt{g}}\mathds{1}_{2\times 2}~.\label{eq:diraceq}
\end{equation}

In writing these expressions, we are allowing ourselves to be agnostic about which coordinates we place on the $S^2$. When needed we will provide explicit, coordinate-dependent expressions as these will be needed to analytically continue to Lorentzian time, see \cref{ap:Geometry}. 
%%%%%%%%%%%%%%%%%%%%%%%%%%%%%%%%%%%%%%%%%%%%%%%%%%%%%%%%%%%%%%%%%
\subsection{Propagators}
%%%%%%%%%%%%%%%%%%%%%%%%%%%%%%%%%%%%%%%%%%%%%%%%%%%%%%%%%%%%%%%%%
Since $B'$ is not a local field, we need to be careful when computing the remaining path integral over it in any correlation function. First we set some notation. Let us define $\Delta_\g$, the \emph{conformal weight} of the $B'$ field, as the solution to: 
\begin{equation}
 \Delta_\g(\Delta_\g-1)=-\frac{q^2\ell^2}{\pi\left(1-\g^2\right)}\equiv -m_B(v)^{2}\ell^2~,\label{eq:deltadef}
\end{equation}
where the right hand side is an emergent mass scale $m_B(v)=\frac{q}{\sqrt{\pi\left(1-\g^2\right)}}$. Notice that, compared to the crude analysis of the previous section, the non-perturbative mass generated for the $B'$ field receives a geometric-series worth of corrections from interactions with the $\eta$ field.

There are two cases of interest that we will now discuss. For $0<m_B(v)^2\ell^2<\frac{1}{4}$, the two solutions to \eqref{eq:deltadef} are real and we will take: 
\begin{equation}
    \Delta_\g=\frac{1}{2}\left(1-\sqrt{1-\frac{4q^2\ell^2}{\pi\left(1-\g^2\right)}}\right)~,
\end{equation}
meaning we have selected the (-) branch of solutions. This ensures $\Delta_\g$ increases as we increase $m_B$. For these solutions, $\Delta_\g$ lies in the range $\Delta_\g\in(0,1/2]$. Conformal weights in this range are often referred to as the \emph{complementary series}. 

Now as we increase the emergent mass scale, $\Delta_\g$ becomes complex and we have
\begin{equation}
    \Delta_\g=\frac{1}{2}\left(1+ i\sqrt{\frac{4q^2\ell^2}{\pi\left(1-\g^2\right)}-1}\right)\equiv\frac{1}{2}+ i\mu~.
\end{equation}
meaning we have chosen the $(+)$ branch. Conformal weights in this range are referred to as the \emph{principal series} and the imaginary part $\mu$ now increases as we increase $m_B$, and for large $m_B$ we have $\mu\approx m_B\ell$ \citep{Anous:2020nxu}. Of course, all subsequent equations will be symmetric under $\Delta_\g\rightarrow1-\Delta_\g$ so our choices of branch are made simply for our convenience. The case where $m_B=0$ is a special point, where $\Delta_\g$ is said to be in the \emph{discrete series} \citep{Anninos:2023lin, Chen:2026bhq,Farnsworth:2024yeh}, see \citep{Sun:2021thf,Hinterbichler:2026xqf} for a recent discussion on the representation theory of the de Sitter isometry group.

Now, since $B'$'s zero-mode is removed, its propagator satisfies a modified equation: 
\begin{equation}
\frac{1-\g^2}{4\pi}\left(-\nabla_\mathbf{x}^2-\frac{\Delta_\g(\Delta_\g-1)}{\ell^2}\right)G^{\Delta_\g}_{B'}(\mathbf{x},\mathbf{y})=\frac{\delta(\mathbf{x}-\mathbf{y})}{\sqrt{g}}-\frac{1}{4\pi\ell^2}~,\label{eq:Bprimepropagator}
\end{equation}
where the constant shift on the right hand side captures the zero-mode removal \citep{Epstein:2014jaa,Anninos:2023lin,Chakraborty:2023eoq,Chakraborty:2025mhh}. The solution is:
\begin{equation}
G_{B'}^{\Delta_\g}(\mathbf{x},\mathbf{y})=\frac{4\pi}{1-\g^2}\left[ \cG^{\Delta_\g}(\mathbf{x},\mathbf{y}) +\frac{1}{4\pi\Delta_\g(\Delta_\g-1)}\right]~,\label{eq:Bprimepropagator2}
\end{equation}
where $\cG^{\Delta_\g}$ denotes the standard two-point function of a free massive scalar on the $S^2$, with the typical identification \eqref{eq:deltadef}: %$\Delta(\Delta-1)=-\frac{q^2\ell^2}{\pi\left(1-\g^2\right)}\equiv-m^2\ell^2$:
\begin{equation}\label{eq:massivepropagatordef}
\cG^{\Delta_\g}(\mathbf{x},\mathbf{y})\equiv \frac{\Gamma(\Delta_\g)\Gamma(1-\Delta_\g)}{4\pi} {_2}F_1\left(\Delta_\g,1-\Delta_\g; 1; 1-\frac{u^E_{\mathbf{x}\mathbf{y}}}{2} \right)~.
\end{equation}
As we will see this massive propagator will naturally appear in correlation functions below. 
The massive two-point function above naturally depends on the geodesic distance $\ell \Theta_{\mathbf{x}\mathbf{y}}$ on the $S^2$, through the variable
\begin{equation}
    u^E_{\mathbf{x}\mathbf{y}}\equiv 2\sin^2\frac{\Theta_{\mathbf{x}\mathbf{y}}}{2}~,
\end{equation}
(see \cref{ap:Geometry} for our conventions) which will be useful when analytically continuing to Lorentzian de Sitter. Finally, unlike $\cG^{\Delta_\g}$, we see that $G^{\Delta_\g}_{B'}(\mathbf{x},\mathbf{y})$ admits a smooth massless limit. Let us define: 
 \begin{equation}
     G^{\Delta_\g=0}_{B'}(\mathbf{x},\mathbf{y})\equiv \lim_{\Delta_\g\to0} G^{\Delta_\g}_{B'}(\mathbf{x},\mathbf{y})=\frac{-1}{1-\g^2}\left(1+\log\frac{u^E_{\mathbf{x}\mathbf{y}}}{2}\right)~.
 \end{equation}
 This quantity will appear below. 
%%%%%%%%%%%%%%%%%%%%%%%%%%%%%%%%%%%%%%%%%%%%%%%%%%%%%%%%%%%%%%%%%
\subsection{Exact correlation functions}
%%%%%%%%%%%%%%%%%%%%%%%%%%%%%%%%%%%%%%%%%%%%%%%%%%%%%%%%%%%%%%%%%
%%%%%%%%%%%%%%%%%%%%%%%%%%%%%%%%%%%%%%%%%%%%%%%%%%%%%%%%%%%%%%%%%
\subsubsection{Two-point function}
%%%%%%%%%%%%%%%%%%%%%%%%%%%%%%%%%%%%%%%%%%%%%%%%%%%%%%%%%%%%%%%%%
The first non-trivial correlation function we can compute is the two-point function: 
\begin{equation}
\left\langle\bar\eta^{\alpha}(\mathbf{x})\eta_{\beta}(\mathbf{y})\right\rangle_c   =-\left.\frac{\delta^2W\left[\bar\theta,\theta\right]}{\delta\theta_{\alpha}(\mathbf{x})\delta\bar{\theta}^{\beta}(\mathbf{y})}\right\rvert_{\bar\theta,\theta=0}= \sum_{\sigma =\pm} \left\langle e^{i\sigma\frac{\g}{2}\left(B'(\mathbf{x})-B'(\mathbf{y})\right)}\right\rangle \left(P_{-\sigma}\cdot S(\mathbf{x},\mathbf{y})\cdot P_{\sigma}\right)_{\beta}^{~\,\,\,\alpha} \, ,  
\end{equation}
where all we need to do is compute the vertex operator expectation value:   
\begin{equation}
    \Big\langle  e^{i\sigma\frac{\g}{2}\left(B'(\mathbf{x})-B'(\mathbf{y})\right)}\Big\rangle=e^{-W_{\rm ST}[0,0]}\int D B'  e^{-\int_{S^2} \dd^2 w \sqrt{g} \left[ \frac{1-\g^2}{8\pi}  B'\left(-\nabla^2+\frac{\Delta(1-\Delta)}{\ell^2}\right) B' -B'J\right]}\nonumber~,\label{eq:divergentcorr}
\end{equation}
and where, on the right hand side, we have introduced the source:
\begin{equation}
    J(\mathbf{w})\equiv i \sigma \frac{\g}{2}\left[\frac{\delta(\mathbf{x}-\mathbf{w})}{\sqrt{g}}-\frac{\delta(\mathbf{y}-\mathbf{w})}{\sqrt{g}}\right]~.
\end{equation}
Since the above quantity involves a Gaussian integral, we simply need to complete squares, yielding: 
\begin{equation}
    \Big\langle e^{i\sigma\frac{\g}{2}\left(B'(\mathbf{x})-B'(\mathbf{y})\right)}\Big\rangle=e^{\frac{1}{2}\int_{S^2\times S^2}\dd^2 w\,\dd^2 z \sqrt{g_w}\sqrt{g_z}J(\mathbf{w})G^{\Delta_\g}_{B'}(\mathbf{w},\mathbf{z})J(\mathbf{z})}~.
\end{equation}
However, as it stands, this expression suffers from ultraviolet divergences stemming from the fact that we have neglected to regularize our vertex operators. In \cref{app:regularization} we give details on our regularization procedure following \citep{Aguilera-Damia:2026dbk}, which amounts to a wavefunction renormalization of the $\eta$ fields as mentioned above. With this in hand, the final answer in our scheme is 
\begin{equation}
\cQ_2(\mathbf{x},\mathbf{y})\equiv \Big\langle  e^{i\sigma\frac{\g}{2}\left(B'(\mathbf{x})-B'(\mathbf{y})\right)}\Big\rangle_{\rm reg.}=e^{\frac{\g^2}{4\left(1-\g^2\right)}\left(\psi(\Delta_\g)+\psi(1-\Delta_\g)+2\gamma_E-1\right)}e^{\frac{\pi\g^2}{1-\g^2}\cG^{\Delta_\g}(\mathbf{x},\mathbf{y})}~,\label{eq:Qdef}
\end{equation}
which we note is independent of $\sigma$. Finally, since 
\begin{equation}
S(\mathbf{x},\mathbf{y})_{\beta}^{~\,\,\,\alpha}=\sum_{\sigma =\pm} \left(P_{-\sigma}\cdot S(\mathbf{x},\mathbf{y})\cdot P_{\sigma}\right)_{\beta}^{~\,\,\,\alpha} \,  
\end{equation}
(see \eqref{eq:fermicorridentity}), we conclude that: 
\begin{equation}\label{eq:exactST2pt}
\boxed{\left\langle\bar\eta^{\alpha}(\mathbf{x})\eta_{\beta}(\mathbf{y})\right\rangle_c  = \cQ_2(\mathbf{x},\mathbf{y})\times S(\mathbf{x},\mathbf{y})_{\beta}^{~\,\,\,\alpha}}~.
\end{equation}
We see that the coupling between $\eta$ and $\Psi$ results in a dressing of the free fermion two-point function $S(\mathbf{x},\mathbf{y})$ by the function $\cQ_2(\mathbf{x},\mathbf{y})$, which approaches $1$ as we send $\g\to 0$. Moreover, the two-point function has a finite limit when we send $\Delta_\g\to0$ (or equivalently $q\to0$). In this limit the theory becomes a CFT, and the $J_\Psi\cdot J_\eta$ coupling results in a shift in the conformal dimension of the $\eta$ field. This is most obviously deduced from the following expression:
\begin{equation}\label{eq:discreteserq2}
  \lim_{\Delta_\g\to0} \left\langle\bar\eta^{\alpha}(\mathbf{x})\eta_{\beta}(\mathbf{y})\right\rangle_c  = S(\mathbf{x},\mathbf{y})_{\beta}^{~\,\,\,\alpha}\left(\frac{2 e^{-1}}{u_{\mathbf{x}\mathbf{y}}^E}\right)^{\frac{\g^2}{4(1-\g^2)}}~.
\end{equation}
For example, using the expression for the Dirac propagator in stereographic coordinates on the sphere \eqref{eq:diracstereo3}: 
\begin{equation}
  \lim_{\Delta_\g\to0} \left\langle\bar\eta^{\alpha}(\mathbf{x})\eta_{\beta}(\mathbf{y})\right\rangle_c  = 
\frac{{ e}^{-\frac{\g^2}{4(1-\g^2)}}}{4\pi\ell \left(\frac{u^E_{\mathbf{x}\mathbf{y}}}{2}\right)^{\frac{1}{2}+\frac{\g^2}{4(1-\g^2)}}}\begin{pmatrix}0 &\frac{\bar z_\mathbf{x}-\bar z_\mathbf{y}}{| z_\mathbf{x}- z_\mathbf{y}|}\\\frac{z_\mathbf{x}-z_\mathbf{y}}{|z_\mathbf{x}-z_\mathbf{y}|} &0\end{pmatrix}_{{\beta}}^{~\,\,\,\,\,\,\,\,\,\,\, {\alpha}} ~,
\end{equation}
one  can read off that the $\eta$ fermion has conformal weight $\frac{1}{2}+\frac{\g^2}{4(1-\g^2)}$ in the $q=0$ theory. Note that this shift in the conformal dimension resums a geometric series of loop diagrams in the coupling $v$. We could further split this into left- and right-moving conformal dimensions, but this will be not be necessary for our purposes. 

Having obtained exact expressions for the two-point function, we note that a simple diagnostic of whether the massless field $\eta$ interacted with a heavy particle in its cosmological evolution is to form the ratio:
\begin{equation}
    \cQ_2(\mathbf{x},\mathbf{y})=\frac{\left\langle\bar\eta^{\alpha}(\mathbf{x})\eta_{\beta}(\mathbf{y})\right\rangle_{\rm c}}{\left\langle\bar\eta^{\alpha}(\mathbf{x})\eta_{\beta}(\mathbf{y})\right\rangle_{\rm free}}~,\label{eq:dressingdef}
\end{equation}
and to ask how much this ratio differs from a constant, for example on a log-log plot. We present such a comparison in figures \ref{fig:Q2RatioCS} and \ref{fig:Q2RatioPS} below. 

Let us now touch base with the flat space analysis from the previous section. First, we must verify that the flat space limit of the two-point function \eqref{eq:exactST2pt} matches \eqref{eq:flatspace_correction}. For this we simply need to analyze the dressing factor $\cQ_2$ in \eqref{eq:Qdef}.
To understand the flat space limit, it is useful to look at the differential equation satisfied by $\cG^{\Delta_\g}$ in terms of $u^E_{\mathbf{x}\mathbf{y}}$ away from the coincident point limit:
\begin{equation}
    u^E_{\mathbf{x}\mathbf{y}}\left(u^E_{\mathbf{x}\mathbf{y}}-2\right) \cG^{\Delta_\g''}\left(u^E_{\mathbf{x}\mathbf{y}}\right)+2\left(u^E_{\mathbf{x}\mathbf{y}}-1\right)\cG^{\Delta_\g'}\left(u^E_{\mathbf{x}\mathbf{y}}\right)+m_B(v)^2\ell^2 \cG^{\Delta_\g}\left(u^E_{\mathbf{x}\mathbf{y}}\right)=0~.\label{eq:diffeqsphere2pt}
\end{equation}
The flat space limit is achieved by taking $\ell\to\infty$ while keeping $|\mathbf{x}-\mathbf{y}|^2\equiv2\ell^2 u^E_{\mathbf{x}\mathbf{y}}$ fixed in the limit. From \eqref{eq:udefstereo} we see that this is precisely the interpretation of the Euclidean flat-space invariant distance in the $\ell\to\infty$ limit. Changing variables in \eqref{eq:diffeqsphere2pt} and denoting $|\mathbf{x}-\mathbf{y}|=r$, the differential equation becomes: 
\begin{equation}
\left[ \left(\frac{r^3}{4\ell^2}-r \right)\partial^{2}_r + \left( \frac{3r^2}{4\ell^2}-1\right)\partial_r + m_B(v)^2 r \right] \cG^\Delta(r) \underset{\ell\to\infty}{\approx} \left[-r \partial_r^2 - \partial_r + m_B(v)^2 r \right]\cG^\Delta(r) = 0 \, .
\end{equation}
The right hand side has now become a Bessel differential equation, allowing us to conclude: 
\begin{equation}
\lim_{\ell\to\infty}\cG^{\Delta_\g}(u^E_{\mathbf{x}\mathbf{y}})=\frac{1}{2\pi}K_0(m_B(v)|\mathbf{x-\mathbf{y|)}}~,
\end{equation}
and hence
\begin{equation}
\cQ_2^{\rm flat}(\mathbf{x},\mathbf{y})\equiv\lim_{\ell\to\infty}\cQ_2(\mathbf{x},\mathbf{y})=e^{\frac{v^2}{2\left(1-v^2\right)}\left[K_0(m_B(v)|\mathbf{x}-\mathbf{y}|)+\log(m_B(v)\ell)+\gamma_E-\frac{1}{2}\right]}~.\label{eq:q2flat}
\end{equation}
The addition of the $\log(m_B(v)\ell)$ term ensures that $\cQ_2^{\rm flat}$ has the same  coincident point limit as $\cQ_2$, and hence is a scheme-dependent UV artifact. 

Looking at \eqref{eq:q2flat}, we see that the non-perturbative two-point function is an exponential resummation of the one-loop correction.  Working to second order in $v$ we find 
\begin{equation}
    \cQ_2^{\rm flat}(\mathbf{x},\mathbf{y})=1+\frac{\g^2}{2}\left[K_0\left(m_B|\mathbf{x}-\mathbf{y}|\right)+C'\right]+\dots
\end{equation}
matching \eqref{eq:flatspace_correction} with the identification $m_B=m_B(0)$. Rather than working perturbatively in $v$, we could choose to work in a long-distance expansion in which we treat $K_0(m_B(v)|\mathbf{x}-\mathbf{y}|)$ as the small parameter. This would resum several self-energy diagrams but the essential lessons remain the same. The corrections require exponential precision to measure and are essentially invisible to the effective theory at large distances.

Let us now perform the same analysis on the $S^2$. The first issue we must deal with is that $u^E_{\mathbf{x}\mathbf{y}}\in [0,2]$, meaning no long-distance limit truly exists in Euclidean signature. Nevertheless upon analytic continuation to Lorentzian de Sitter by taking $u^E_{\mathbf{x}\mathbf{y}}\to u^L_{\mathbf{x}\mathbf{y}}$, we now have access to spacelike separations for which $u^L_{\mathbf{x}\mathbf{y}}\gg2$ so long as we wait long enough. At long distances $\cG^{\Delta_\g}$ decays to zero and so:
\begin{align}
    &\cQ_2^{}(\mathbf{x},\mathbf{y})\underset{u^{L}_{\mathbf{x}\mathbf{y}}\to\infty}{\approx}e^{\frac{\g^2}{4\left(1-\g^2\right)}\left(\psi(\Delta_\g)+\psi(1-\Delta_\g)+2\gamma_E-1\right)}\left\lbrace1+\frac{\pi \g^2}{1-\g^2}\cG^\Delta(\mathbf{x},\mathbf{y})+\dots\right\rbrace\nonumber\\&\approx C\left\lbrace 1+\frac{\g^2}{4\left(1-\g^2\right)}\left[\frac{\Gamma(\Delta_\g)\Gamma(1-2\Delta_\g)}{\Gamma(1-\Delta_\g)}\left(\frac{u^{L}_{\mathbf{x}\mathbf{y}}}{2}\right)^{-\Delta_\g}+\left(\Delta_\g\rightarrow 1-\Delta_\g\right)\right]+\dots\right\rbrace\, ,\label{eq:q2largeu}%\frac{\Gamma(1-\Delta_\g)\Gamma(2\Delta_\g-1)}{\Gamma(\Delta_\g)}\left(\frac{u^{L}_{\mathbf{x}\mathbf{y}}}{2}\right)^{-1+\Delta_\g}\right]+\dots\right\rbrace\label{eq:q2largeu}
\end{align}
where we have written the scheme-dependent constant as 
\begin{equation}
C\equiv e^{\frac{\g^2}{4\left(1-\g^2\right)}\left(\psi(\Delta_\g)+\psi(1-\Delta_\g)+2\gamma_E-1\right)}
\end{equation}
and we immediately notice that this quantity decays at most polynomially in the invariant distance $u^L_{\mathbf{x}\mathbf{y}}$ unlike its flat-space analog. 

We will now analyze the separate cases for $\Delta_\g$ (complementary or principal series) below. 
%%%%%%%%%%%%%%%%%%%%%%%%%%%%%%%%%%%%%%%%%%%
\paragraph{Complementary Series}{\hfill}
%%%%%%%%%%%%%%%%%%%%%%%%%%%%%%%%%%%%%%%%%%%

Now we tune the emergent mass scale to be light, meaning $\Delta_\g$ is in the complementary series. In this case only one of the two falloffs in \eqref{eq:q2largeu} survives at large distances:  
\begin{equation}
    \cQ_2^{}(\mathbf{x},\mathbf{y})\underset{u^{L}_{\mathbf{x}\mathbf{y}}\to\infty}{\approx}C\left\lbrace1+\frac{\g^2}{4\left(1-\g^2\right)}\frac{\Gamma(\Delta_\g)\Gamma(1-2\Delta_\g)}{\Gamma(1-\Delta_\g)}\left(\frac{u^{L}_{\mathbf{x}\mathbf{y}}}{2}\right)^{-\Delta_\g}+\dots\right\rbrace
\end{equation}
where recall that $\Delta_\g\in(0,1/2]$. In the global coordinates \eqref{eq:globalstandard} (with chordal distance given in \eqref{ap:cordalgolbal2} with $\tau'=\tau$) we find:\footnote{We have explicitly assumed $\tau$ is large and used the approximation $\cosh\tau\approx e^\tau/2$~. } 

\begin{equation}
    \cQ_2^{}(\mathbf{x},\mathbf{y})\underset{u^{L}_{\mathbf{x}\mathbf{y}}\to\infty}{\approx}C\left\lbrace1+\frac{\g^2}{4\left(1-\g^2\right)}\frac{\Gamma(\Delta_\g)\Gamma(1-2\Delta_\g)}{\Gamma(1-\Delta_\g)}e^{-2\Delta_\g\tau}\left\lvert\frac{\sin\left(\frac{\varphi-\varphi'}{2}\right)}{2}\right\rvert^{-2\Delta_\g}+\dots\right\rbrace~.
\end{equation}
 In inflationary models, $\tau$ denotes the time of the reheating surface in $e$-folds (a fixed parameter in any inflationary model), and we will loosely refer to this time as the \emph{number of $e$-folds}. Notice that the magnitude of the correction decays at a rate set by $\Delta_\g$. However, we would like to highlight that, once the number of $e$-folds is set, the fate of whether this correction is visible in some theoretical CMB measurement depends on whether $\g$ is tuned close enough to 1, which can offset the suppression. It is genuinely hard to do this while staying in the complementary series without \emph{also} fine tuning the coupling constant $q$. The takeaway that we hope we are imparting on the reader, is that measuring this correction is not as hopeless as it would be in flat space, since the suppression does not decay exponentially with coordinate distance across the sky. In figure \ref{fig:Q2RatioCS}, we present a log-log plot of the dressing function \eqref{eq:dressingdef} in the coordinates \eqref{ap:cordalgolbal2} for an exchanged particle in the complementary series, in the case where we have 7.6 $e$-folds, for various (large) choices of $\g$. The important observation is that this function is far from saturating to a constant for arbitrary separations $\varphi$ across the late-time sky. Perhaps this is to be expected given that the exchanged particles are light compared to the de Sitter scale $\ell$. 

Our next check will be to compare whether the correction resembles a contact term (as was the case in flat space) if we take the emergent mass scale to be parametrically large.

\begin{figure}[t!]
    \centering
    \includegraphics[width=0.48\linewidth]{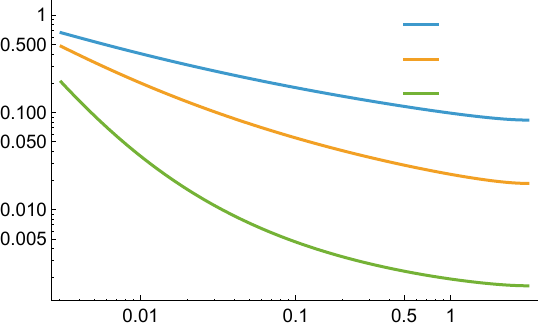}\hfill
    \includegraphics[width=0.48\linewidth]{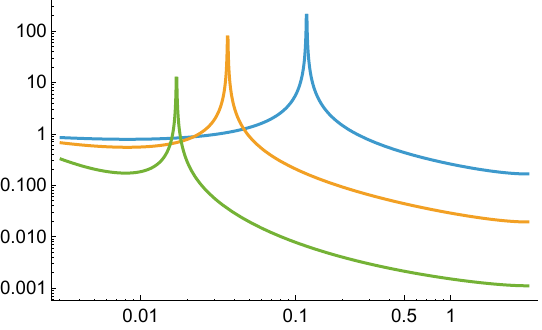}
    \put(-250,0){$\varphi$}
    \put(-460,145){$\mathcal{Q}_2$}
    \put(-235,145){$\left\lvert\mathcal{Q}_2/\mathcal{Q}_2^{\tn{1-loop}}\right\rvert$}
    \put(-5,0){$\varphi$}
    \put(-285,126){$v=0.7$}
    \put(-285,111){$v=0.8$}
    \put(-285,96){$v=0.9$}
    \caption{\emph{Left}: Late-time profile of $\cQ_2(\mathbf{x},\mathbf{y})$ with $\Delta_\g$ in the complementary series. Using the global coordinates \eqref{eq:globalstandard}, the insertion points are located at $\mathbf{x}=(\tau,0)$ $\mathbf{y}=(\tau,\varphi)$ with $\tau = 7.6$, $q \ell = 0.3$, and $\varphi\in (0,\pi)$. Recall that $\cQ_2$ measures the deviation of the fermion two-point function from its free limit.  \emph{Right:} Ratio between the exact result and the one-loop approximation $\mathcal{Q}_2/\mathcal{Q}_2^{\tn{1-loop}}$, where $\cQ_2^{\rm 1-loop}$ is obtained by expanding the exact answer to  $\cO\left(\g^2\right)$. As expected, the ratio is far from 1 for these values of $\g$. The spike in this plot stems from the one-loop approximation going negative.}
    \label{fig:Q2RatioCS}
\end{figure}

%%%%%%%%%%%%%%%%%%%%%%%%%%%%%%%%%%%%%%%%%%%
\paragraph{Principal Series}\hfill
%%%%%%%%%%%%%%%%%%%%%%%%%%%%%%%%%%%%%%%%%%%

When $\Delta_\g$ is in the principal series, the leading behavior of $\cQ_2$ at long distances now becomes
\begin{equation}
    \cQ_2^{}(\mathbf{x},\mathbf{y})\underset{u^{L}_{\mathbf{x}\mathbf{y}}\to\infty}{\approx}C\left\lbrace1+\frac{\g^2}{4\left(1-\g^2\right)}\sqrt{\frac{4\pi}{\mu \sinh(2\pi\mu)\, u_{\mathbf{x}\mathbf{y}}^L}}\cos\left({\mu}\log(2u_{\mathbf{x}\mathbf{y}}^L)+\frac{\alpha}{2}\right)+\dots\right\rbrace
\end{equation}
with 
\begin{equation}
    e^{i\alpha}\equiv \frac{\Gamma\left(\frac{1}{2}-i\mu\right)\Gamma\left({i\mu}\right)}{\Gamma\left(\frac{1}{2}+i\mu\right)\Gamma\left(-{i\mu}\right)}~.
\end{equation}
This resembles the famed cosmological collider signal of \citep{Arkani-Hamed:2015bza}, but we emphasize now that it is visible in the two-point function of the massless fermions, rather than just in their four-point functions, which we will analyze in the next section.

Plugging in the global coordinate dependence \eqref{ap:cordalgolbal2} with $\tau'=\tau$ we find
\begin{equation}
    \frac{\cQ_2^{}(\mathbf{x},\mathbf{y})}{C}\underset{u^{L}_{\mathbf{x}\mathbf{y}}\to\infty}{\approx}1+\frac{\g^2}{\left(1-\g^2\right)}\frac{e^{-\pi\mu-\tau}}{\left\lvert\sin\frac{\varphi-\varphi'}{2}\right\rvert}\sqrt{\frac{\pi}{\mu (1-e^{-4\pi\mu})}}\cos\left({2\tau\mu}+{\mu}\log\left[\sin^2\frac{\varphi-\varphi'}{2}\right]+\frac{\alpha}{2}\right)+\dots~,\label{eq:twopointcorrectionpserieslatetime}
\end{equation}
and now notice that the overall decay of this correction in the number of $e$-foldings is independent of the emergent mass scale of the exchanged particles, and neither is the decay in space dependent on the mass scale. The strongest signal of a principal series exchange is that this correction oscillates  with the logarithm of the spatial coordinate separation, as expected \citep{Arkani-Hamed:2018kmz,Arkani-Hamed:2015bza,Pimentel:2022fsc,Pimentel:2026kqc,Ferreira:2026tyj,Qin:2022lva,Wang:2022eop,Arkani-Hamed:2023kig,McCulloch:2024hiz,Wang:2025qww,Aoki:2026vbc,Qin:2026yuo,McCune:2026mem,Henn:2026lfz}, where the oscillation frequency is set by $\mu$. It was also noted in \citep{Arkani-Hamed:2015bza} that this correction is suppressed by a factor of $e^{-\pi\mu}$, which should be contrasted with the Boltzmann probability of producing a particle of mass labeled by $\mu$ at the de Sitter temperature $T=(2\pi\ell)^{-1}$, which would be $e^{-2\pi\mu}$. The authors of \citep{Arkani-Hamed:2015bza} interpreted this as an interference effect between the histories that produce particles and those that don't. 

It would be much more difficult to reproduce the one-loop correction to the two-point function given in \eqref{eq:twopointcorrectionpserieslatetime} that would arise from the one-loop cosmological correlator diagram equivalent of \eqref{eq:oneloop}, see \citep{Bianchi:2026ecv,
Henn:2026lfz,McCune:2026mem,Qin:2026yuo,Aoki:2026vbc,Pimentel:2026kqc,Ahmed:2026qtc,Xianyu:2022jwk,Sachs:2026gcr,Grafe:2026qsm} for recent developments in this direction. But now that we have the correction in hand the lesson is rather simple: this correction is not suppressed by the large-distance/low-momentum expansion, the UV and IR mix. Particularly, while taking $\mu$ large does indeed suppress the correction, it fails to do so in a way that makes it ultra-local, as is what happens in flat space. So it would seem that a massive exchange would \emph{not} be captured by a tower of irrelevant operators as we crank $\mu$ higher. All of this is governed by the de Sitter isometries, like in AdS/CFT, however the oscillatory behavior is the unique feature in de Sitter whose origin is the time dependence of spacetime.

In figure \ref{fig:Q2RatioPS}, we present a log-log plot of the dressing function \eqref{eq:dressingdef} in the coordinates \eqref{ap:cordalgolbal2} for an exchanged particle in the principal series, in the case where we the universe experiences 7.6 $e$-folds. We notice that the dressing function oscillates around a constant with a polynomially decaying envelope in the angular separation.  For heavy exchanges, the tree level approximation seems to do well at large angular separations for moderate couplings, as shown in \cref{fig:Q2RatioPS}.

\begin{figure}[t!]
    \centering
    \includegraphics[width=0.48\linewidth]{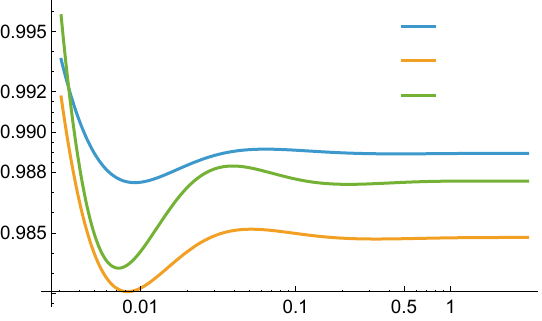}\hfill
    \includegraphics[width=0.5\linewidth]{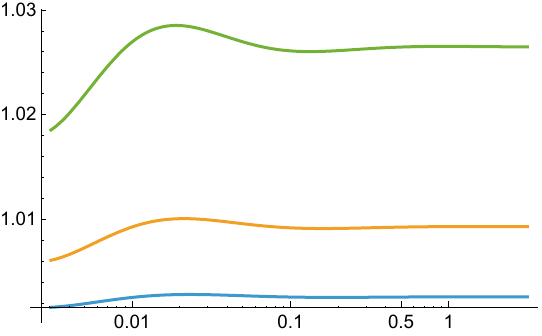}
    \put(-250,0){$\varphi$}
     \put(-458,150){$\mathcal{Q}_2$}
    \put(-240,150){$\left\lvert\mathcal{Q}_2/\mathcal{Q}_2^{\tn{1-loop}}\right\rvert$}
    \put(-5,0){$\varphi$}
    \put(-286,122){$v=0.3$}
    \put(-286,107){$v=0.4$}
    \put(-286,92){$v=0.5$}
    \caption{\emph{Left}: Late-time profile of $\cQ_2(\mathbf{x},\mathbf{y})$  with $\Delta_\g$ in the principal series. Using the global coordinates \eqref{eq:globalstandard}, the insertion points are located at $\mathbf{x}=(\tau,0)$ $\mathbf{y}=(\tau,\varphi)$ with $\tau = 7.6$, $q \ell = 1.6$, and $\varphi\in (0,\pi)$, and we notice the tell-tale oscillations of an exchanged particle in the principal series. Recall that $\cQ_2$ measures the deviation of the fermion two-point function from its free limit. \emph{Right:} Ratio between the exact result and the one-loop approximation $\mathcal{Q}_2/\mathcal{Q}_2^{\tn{1-loop}}$, where $\cQ_2^{\rm 1-loop}$ is obtained by expanding the exact answer to  $\cO\left(\g^2\right)$. Note that, even for these larger values of $\g$, the ratio approaches a constant near 1 unlike the behavior found in the right-hand panel of \cref{fig:Q2RatioCS}.}
    \label{fig:Q2RatioPS}
\end{figure}

%%%%%%%%%%%%%%%%%%%%%%%%%%%%%%%%%%%%%%%%%%%%%%%%%%%%%%%%%%%%%%%%%
\subsubsection{Four-point function}
%%%%%%%%%%%%%%%%%%%%%%%%%%%%%%%%%%%%%%%%%%%%%%%%%%%%%%%%%%%%%%%%%
\begin{figure}[t!]
    \centering
     \begin{tabular}{cc}
     \includegraphics[width=0.47\linewidth]{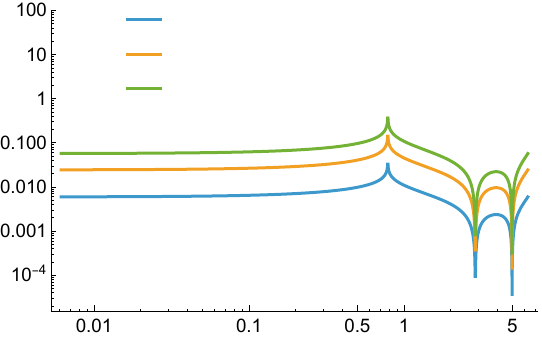} &
    \includegraphics[width=0.47\linewidth]{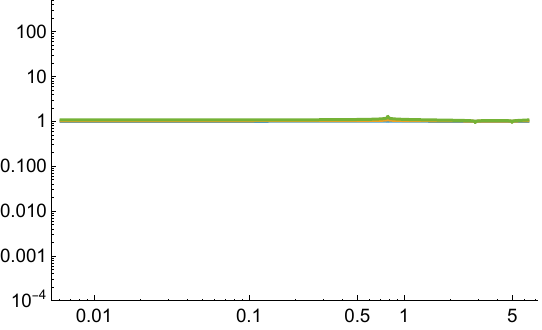}\\
    \includegraphics[width=0.47\linewidth]{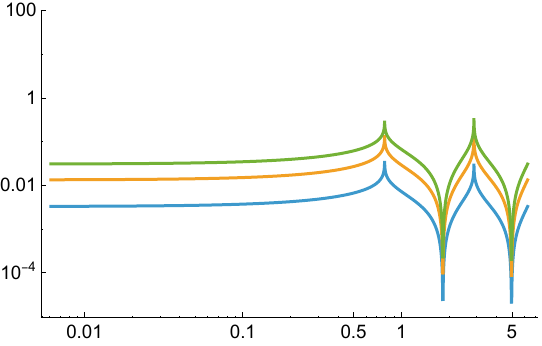}
    &\includegraphics[width=0.47\linewidth]{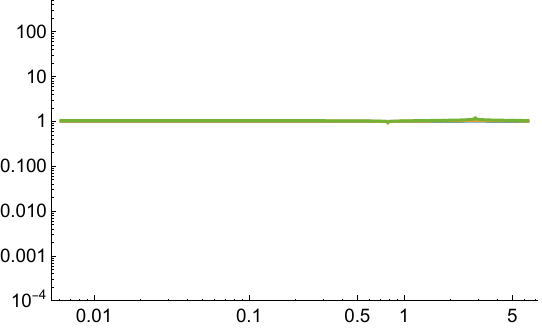}
    \end{tabular}
    \put(-245,-140){$\varphi$}
    \put(-465,155){$\lvert F_1\rvert$}
    \put(-245,145){$\left\lvert \tfrac{F_1}{F_1^{\tn{tree}}}\right\rvert$}
     \put(-465,8){$\lvert F_3\rvert$}
    \put(-245,-5){$\left\lvert \tfrac{F_3}{F_3^{\tn{tree}}}\right\rvert$}
    \put(-10,-140){$\varphi$}
    \put(-392,137){$\g=0.1$}
    \put(-392,123){$\g=0.2$}
    \put(-392,109){$\g=0.3$}
    \caption{Log-log plot of the late time profile of the four-point functions $F_1$ and $F_3$ given in \eqref{eq:correlators-a} and \eqref{eq:correlators-c}, with the exchanged particles lying in the complementary series. In the coordinates \eqref{eq:globalstandard}, the insertion points are at $\mathbf{x}_1=(7.6,\frac{\pi}{4})$ $\mathbf{x}_2=(7.6,\frac{11}{12}\pi)$, $\mathbf{x}_3 = (7.6, \frac{19}{12}\pi)$ and $\mathbf{x}_4 = (7.6,\varphi)$ (corresponding to a de Sitter with 7.6 $e$-folds) with $q \ell = 0.3$. In the right hand column, we compare these four-point functions with their tree-level approximations, taken by expanding $F_3$ to $\cO(\g^2)$. As expected for small values of $\g$, the exact and tree-level approximations agree significantly. }
    \label{fig:comparisoncCSWC}
\end{figure}
Having spent some time analyzing the two-point function, we now pass to an analysis of the four-point correlation-function of $\eta$'s. The procedure for deriving the connected four-point function of neutral fermions follows almost exactly the two-point function calculation. We find:
\begin{align}
    &\langle \bar\eta^{\alpha}(\mathbf{x}_1)\eta_{\beta}(\mathbf{x}_2)\bar\eta^\gamma(\mathbf{x}_3)\eta_\delta(\mathbf{x}_4)\rangle_c=\left.\frac{\delta^4W_{}\left[\bar\theta,\theta\right]}{\delta\theta_{\alpha}(\mathbf{x}_1)\delta\bar{\theta}^{\beta}(\mathbf{x}_2)\delta\theta_{\gamma}(\mathbf{x}_3)\delta\bar{\theta}^{\delta}(\mathbf{x}_4)}\right\rvert_{\bar\theta,\theta=0}\nonumber\\
    &=\sum_{\sigma_1,\sigma_2=\pm} \Bigg[\cQ_4(\sigma_i,\mathbf{x}_i)\left(P_{-\sigma_1}\cdot S(\mathbf{x}_1,\mathbf{x}_2)\cdot P_{\sigma_1}\right)_{\beta}^{~\,\,\,\alpha}\left(P_{-\sigma_2}\cdot S(\mathbf{x}_3,\mathbf{x}_4)\cdot P_{\sigma_2}\right)_{\delta}^{~\,\,\,\gamma}-\left(\mathbf{x}_2\leftrightarrow\mathbf{x}_4,\,\beta\leftrightarrow\delta\right)\Bigg]~,
\end{align}
with 
\begin{equation}
    \cQ_4(\sigma_i,\mathbf{x}_i)\equiv\left\langle e^{i\sigma_1\frac{\g}{2}\left(B'(\mathbf{x}_1)-B'(\mathbf{x}_2)\right)+i\sigma_2\frac{\g}{2}\left(B'(\mathbf{x}_3)-B'(\mathbf{x}_4)\right)}\right\rangle_{\rm reg.} - \cQ_2(\mathbf{x}_1,\mathbf{x}_2)\cQ_2(\mathbf{x}_3,\mathbf{x}_4)~.
\end{equation}
As we found in the two-point case, the evaluation of the four-point function is down to a set of straightforward Gaussian integrals over the $B'$. Notice that the non-vanishing of $\cQ_4(\sigma_i,\mathbf{x}_i)$ captures the fact that we are studying a genuine interacting theory, with nonzero connected higher-point functions---in other words, the state is not Gaussian, although all manipulations so far have been. 

It is easy to obtain an exact expression for $\cQ_4$ by computing Gaussian integrals and recalling the regularization procedure of \cref{app:regularization}:
\begin{equation}
\cQ_4(\sigma_i,\mathbf{x}_i)=\cQ_2(\mathbf{x}_1,\mathbf{x}_2)\cQ_2(\mathbf{x}_3,\mathbf{x}_4)\left[e^{\frac{\pi\g^2}{1-\g^2}\sigma_1\sigma_2\left(\cG^{\Delta_v}
_{14}-\cG^{\Delta_v}_{24}-\cG^{\Delta_v}_{13}+\cG^{\Delta_v}_{23}\right)}-1\right]
\end{equation}
where we remind the reader that $\cQ_2$ is defined in \eqref{eq:Qdef} and we have denoted $\cG^\Delta_{ij}\equiv \cG^\Delta(\mathbf{x}_i,\mathbf{x}_j)$~. Note that $\cQ_4(\sigma_i,\mathbf{x}_i)$ vanishes if we take $\g\to0$, indicative of the fact that the $\eta$ four-point function is purely disconnected at zero coupling. 

\begin{figure}[t!]
    \centering
     \begin{tabular}{cc}
     \includegraphics[width=0.47\linewidth]{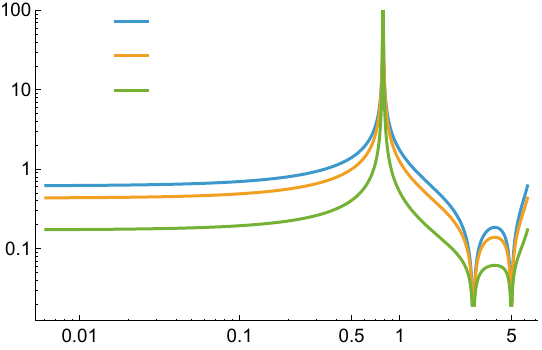} &
    \includegraphics[width=0.47\linewidth]{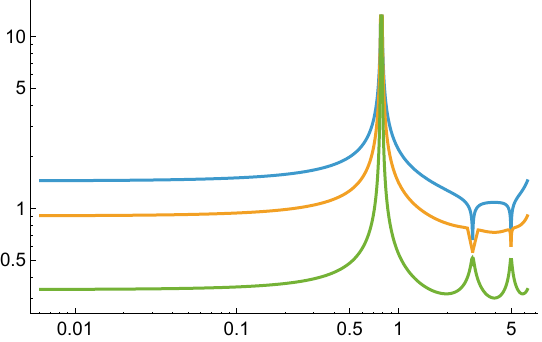}\\
    \includegraphics[width=0.47\linewidth]{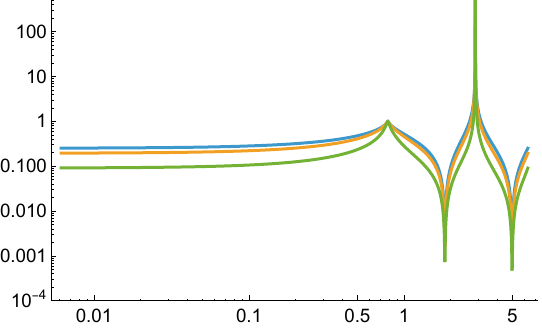}
    &\includegraphics[width=0.47\linewidth]{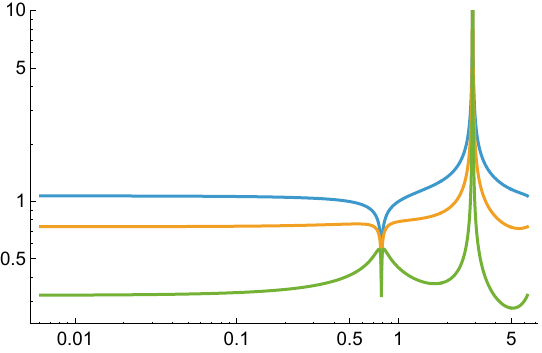}
    \end{tabular}
    \put(-245,-140){$\varphi$}
    \put(-465,155){$\lvert F_1\rvert$}
    \put(-255,145){$\left\lvert \tfrac{F_1}{F_1^{\tn{tree}}}\right\rvert$}
     \put(-465,-5){$\lvert F_3\rvert$}
    \put(-255,-10){$\left\lvert \tfrac{F_3}{F_3^{\tn{tree}}}\right\rvert$}
    \put(-10,-140){$\varphi$}
    \put(-399,140){$\g=0.85$}
    \put(-399,125){$\g=0.9$}
    \put(-399,111.5){$\g=0.93$}
    \caption{Log-log plot of the late time profile of the four-point functions $F_1$ and $F_3$ given in \eqref{eq:correlators-a} and \eqref{eq:correlators-c}, with the exchanged particles lying in the complementary series. In the coordinates \eqref{eq:globalstandard}, the insertion points are at $\mathbf{x}_1=(7.6,\frac{\pi}{4})$ $\mathbf{x}_2=(7.6,\frac{11}{12}\pi)$, $\mathbf{x}_3 = (7.6, \frac{19}{12}\pi)$ and $\mathbf{x}_4 = (7.6,\varphi)$ (corresponding to a de Sitter with 7.6 $e$-folds) with $q \ell = 0.3$. In the right hand column, we compare these four-point functions with their tree-level approximations, taken by expanding $F_3$ to $\cO(\g^2)$. As expected for values of $\g$ near one, the exact and tree-level approximations differ significantly. }
    \label{fig:comparisoncCS}
\end{figure}

We can now write down the complete set of nonzero four-point functions of the massless fermion $\eta$. We will write these in terms of the standard cross ratios $x$ and $\bar x$ defined via: 
\begin{equation}
   \frac{u_{14}^E\,u_{23}^E}{u_{13}^E u_{24}^E}\equiv x\bar x~,\qquad \qquad  \frac{u_{12}^E\,u_{34}^E}{u_{13}^E u_{24}^E}\equiv (1-x)(1-\bar x)~,
   \label{crossratio}
\end{equation}
as well as a pair of quantities which we dub $X$ and $\bar X$ defined via: 
\begin{equation}
    e^{-4\pi\left(\cG^{\Delta_v}_{14}-\cG^{\Delta_v}_{24}-\cG^{\Delta_v}_{13}+\cG^{\Delta_v}_{23}\right)}\equiv X\bar X~,\qquad\qquad e^{-4\pi\left(\cG^{\Delta_v}_{12}-\cG^{\Delta_v}_{24}-\cG^{\Delta_v}_{13}+\cG^{\Delta_v}_{34}\right)}\equiv\left(1-X\right)\left(1-\bar X\right)~.\label{eq:stronglycoupledcrossratio}
\end{equation}
These quantities act as cross-ratios in the non-conformal theory at finite $q$. Notice, for example, that 
\begin{equation}
    \lim_{q\to0}X=x~,\qquad \qquad \lim_{q\to0}\bar X=\bar x ~,
\end{equation}
allowing us to connect directly to the CFT point at $q=0$. Another useful quantity will be the $\g\to0$ limit of these functions:
\begin{align}
    X_0\bar X_0&\equiv \lim_{\g\to0} X\bar X=e^{-4\pi\left(\cG^{\Delta_0}_{14}-\cG^{\Delta_0}_{24}-\cG^{\Delta_0}_{13}+\cG^{\Delta_0}_{23}\right)} ~,\\\left(1-X_0\right)\left(1-\bar X_0\right)&\equiv\lim_{\g\to0}\left(1- X\right)\left(1-\bar X\right)=e^{-4\pi\left(\cG^{\Delta_0}_{12}-\cG^{\Delta_0}_{24}-\cG^{\Delta_0}_{13}+\cG^{\Delta_0}_{34}\right)}~,\label{eq:vto0stronglycoupledcrossratio}
\end{align}
where, following \eqref{eq:deltadef}, $\Delta_0$ is the solution to
\begin{equation}
 \Delta_0(\Delta_0-1)=-\frac{q^2\ell^2}{\pi}~.
\end{equation}

In terms of the definitions above, the nonzero four-point functions (normalized by the two-point functions) are:
\begin{subequations}\label{eq:correlators}
\begin{align}
  F_1\equiv\frac{
    \left\langle \bar\eta^{1}(\mathbf{x}_1)\eta_{2}(\mathbf{x}_2)
    \bar\eta^{1}(\mathbf{x}_3)\eta_{2}(\mathbf{x}_4)\right\rangle_c
  }{
    \left\langle \bar\eta^{1}(\mathbf{x}_1)\eta_{2}(\mathbf{x}_2)\right\rangle
    \left\langle \bar\eta^{1}(\mathbf{x}_3)\eta_{2}(\mathbf{x}_4)\right\rangle
  }
  &= -\left(X\bar X\right)^{-\frac{\g^2}{4(1-\g^2)}}
      \biggl\{\left[\left(X\bar X\right)^{\frac{\g^2}{4(1-\g^2)}}-1\right]
      \notag\\
  &\phantom{{}= -\left(X\bar X\right)^{-\frac{\g^2}{4(1-\g^2)}}}
      {}+\frac{1-\bar x}{\bar x}
      \left[\left((1-X)(1-\bar X)\right)^{\frac{\g^2}{4(1-\g^2)}}-1\right]\biggr\},
      \label{eq:correlators-a}\\[0.75em]
  F_2\equiv\frac{
    \left\langle \bar\eta^{2}(\mathbf{x}_1)\eta_{1}(\mathbf{x}_2)
    \bar\eta^{2}(\mathbf{x}_3)\eta_{1}(\mathbf{x}_4)\right\rangle_c
  }{
    \left\langle \bar\eta^{2}(\mathbf{x}_1)\eta_{1}(\mathbf{x}_2)\right\rangle
    \left\langle \bar\eta^{2}(\mathbf{x}_3)\eta_{1}(\mathbf{x}_4)\right\rangle
  }
  &= -\left(X\bar X\right)^{-\frac{\g^2}{4(1-\g^2)}}
      \biggl\{\left[\left(X\bar X\right)^{\frac{\g^2}{4(1-\g^2)}}-1\right]
      \notag\\
  &\phantom{{}= -\left(X\bar X\right)^{-\frac{\g^2}{4(1-\g^2)}}}
      {}+\frac{1-x}{x}
      \left[\left((1-X)(1-\bar X)\right)^{\frac{\g^2}{4(1-\g^2)}}-1\right]\biggr\},
      \label{eq:correlators-b}\\[0.75em]
 F_3\equiv \frac{
    \left\langle \bar\eta^{1}(\mathbf{x}_1)\eta_{2}(\mathbf{x}_2)
    \bar\eta^{2}(\mathbf{x}_3)\eta_{1}(\mathbf{x}_4)\right\rangle_c
  }{
    \left\langle \bar\eta^{1}(\mathbf{x}_1)\eta_{2}(\mathbf{x}_2)\right\rangle
    \left\langle \bar\eta^{2}(\mathbf{x}_3)\eta_{1}(\mathbf{x}_4)\right\rangle
  }
  &= \frac{
    \left\langle \bar\eta^{2}(\mathbf{x}_1)\eta_{1}(\mathbf{x}_2)
    \bar\eta^{1}(\mathbf{x}_3)\eta_{2}(\mathbf{x}_4)\right\rangle_c
  }{
    \left\langle \bar\eta^{2}(\mathbf{x}_1)\eta_{1}(\mathbf{x}_2)\right\rangle
    \left\langle \bar\eta^{1}(\mathbf{x}_3)\eta_{2}(\mathbf{x}_4)\right\rangle
  }
  = \left\{\left(X\bar X\right)^{\frac{\g^2}{4(1-\g^2)}}-1\right\}.
    \label{eq:correlators-c}
\end{align}
\end{subequations}
The analog of these expressions in the Thirring model are derived in \cref{app:Thir4pt}, see equation \eqref{eq:4ptThirring}. For the $\eta$-$\Psi$ model with an added Thirring-like $J_\eta\cdot J_\eta$ self-interaction for the $\eta$ field, we compute the analogous four-point functions in \cref{ap:addedthirringint}, see equation \eqref{eq:etapsithirring}.

For completeness, we present the answers with the disconnected parts added back in, which turn out to be much simpler: 
\begin{align}
   \frac{ \left\langle \bar\eta^{1}(\mathbf{x}_1)\eta_{2}(\mathbf{x}_2)\bar\eta^1(\mathbf{x}_3)\eta_2(\mathbf{x}_4)\right\rangle}{\left\langle \bar\eta^{1}(\mathbf{x}_1)\eta_{2}(\mathbf{x}_2)\right\rangle\left\langle\bar\eta^1(\mathbf{x}_3)\eta_2(\mathbf{x}_4)\right\rangle}=& 
   \frac{1}{\bar{x}}{\left(X \bar X\right)^{-\frac{\g^2}{4\left(1-\g^2\right)}}}~,\nonumber\\
   \frac{ \left\langle \bar\eta^{2}(\mathbf{x}_1)\eta_{1}(\mathbf{x}_2)\bar\eta^2(\mathbf{x}_3)\eta_1(\mathbf{x}_4)\right\rangle}{\left\langle \bar\eta^{2}(\mathbf{x}_1)\eta_{1}(\mathbf{x}_2)\right\rangle\left\langle\bar\eta^2(\mathbf{x}_3)\eta_1(\mathbf{x}_4)\right\rangle}=& \frac{1}{x}\left(X \bar X\right)^{-\frac{\g^2}{4\left(1-\g^2\right)}}~,\nonumber\\
     \frac{\left\langle \bar\eta^{1}(\mathbf{x}_1)\eta_{2}(\mathbf{x}_2)\bar\eta^2(\mathbf{x}_3)\eta_1(\mathbf{x}_4)\right\rangle}{\left\langle \bar\eta^{1}(\mathbf{x}_1)\eta_{2}(\mathbf{x}_2)\right\rangle\left\langle\bar\eta^2(\mathbf{x}_3)\eta_1(\mathbf{x}_4)\right\rangle}=&\frac{\left\langle \bar\eta^{2}(\mathbf{x}_1)\eta_{1}(\mathbf{x}_2)\bar\eta^1(\mathbf{x}_3)\eta_2(\mathbf{x}_4)\right\rangle}{\left\langle \bar\eta^{2}(\mathbf{x}_1)\eta_{1}(\mathbf{x}_2)\right\rangle\left\langle\bar\eta^1(\mathbf{x}_3)\eta_2(\mathbf{x}_4)\right\rangle}= \left(X \bar X\right)^{\frac{\g^2}{4\left(1-\g^2\right)}}~.
\end{align}
We stress that these results are exact in both coupling constants $\g$ and $q$. 

We can now proceed to analyze these correlators in the hopes of extracting interesting cosmological signals. Since the building blocks are very similar to the two-point function studied in the previous section, expanding the analytical expressions will not reveal much new information. Nevertheless we proceed to plot certain examples of four-point functions.

A useful way to analyze them will be to compare these functions to their respective tree-level approximations. These can be obtained by expanding equations \eqref{eq:correlators-a}-\eqref{eq:correlators-c} to second order in $\g$, yielding: 
\begin{subequations}\label{eq:correlatorstree}
\begin{align}
  F_1^{\rm tree}
  &= -\frac{\g^2}{4}\left\{\log\left(X_0\bar X_0\right)+\frac{1-\bar x}{\bar x}\log\left[\left(1-X_0\right)\left(1-\bar X_0\right)\right]\right\}~,
      \label{eq:correlatorstree-a}\\[0.75em]
  F_2^{\rm tree}
  &\equiv -\frac{\g^2}{4}\left\{\log\left(X_0\bar X_0\right)+\frac{1- x}{ x}\log\left[\left(1-X_0\right)\left(1-\bar X_0\right)\right]\right\}~,
      \label{eq:correlatorstree-b}\\[0.75em]
 F_3^{\rm tree}
  &\equiv  \frac{\g^2}{4}\log\left(X_0\bar X_0\right)~,
    \label{eq:correlatorstree-c}
\end{align}
\end{subequations}
which can be expressed in terms of linear combinations of a collection of massive two-point functions.

\begin{figure}[t!]
    \centering
     \begin{tabular}{cc}
     \includegraphics[width=0.47\linewidth]{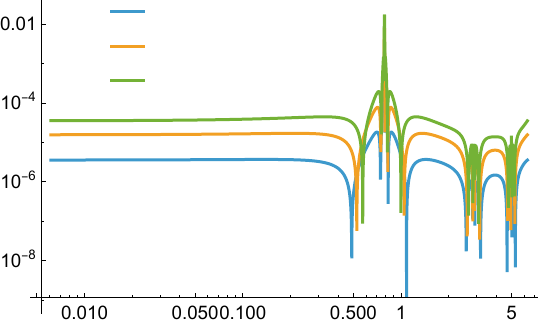} &
    \includegraphics[width=0.47\linewidth]{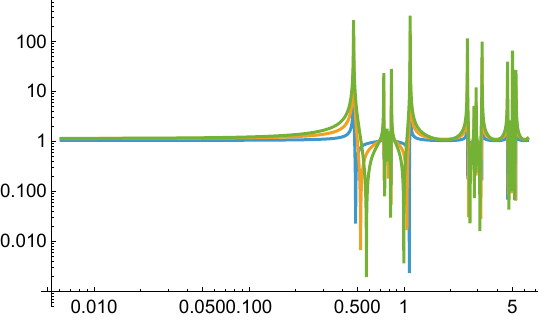}\\
    \includegraphics[width=0.47\linewidth]{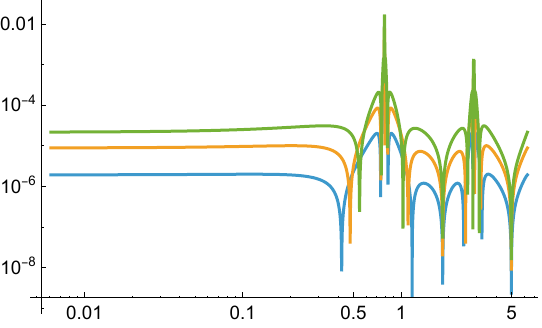}
    &\includegraphics[width=0.47\linewidth]{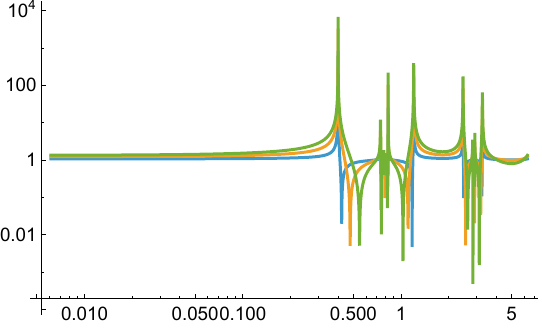}
    \end{tabular}
    \put(-245,-130){$\varphi$}
    \put(-470,145){$\lvert F_1\rvert$}
    \put(-255,145){$\left\lvert \tfrac{F_1}{F_1^{\tn{tree}}}\right\rvert$}
     \put(-470,0){$\lvert F_3\rvert$}
    \put(-255,-10){$\left\lvert \tfrac{F_3}{F_3^{\tn{tree}}}\right\rvert$}
    \put(-10,-130){$\varphi$}
    \put(-396,134){$\g=0.1$}
    \put(-396,120){$\g=0.2$}
    \put(-396,106){$\g=0.3$}
    \caption{Log-log plot of the late time profile of the four-point functions $F_1$ and $F_3$ given in \eqref{eq:correlators-a} and \eqref{eq:correlators-c}, with the exchanged particles lying in the principal series. In the coordinates \eqref{eq:globalstandard}, the insertion points are at $\mathbf{x}_1=(7.6,\frac{\pi}{4})$ $\mathbf{x}_2=(7.6,\frac{11}{12}\pi)$, $\mathbf{x}_3 = (7.6, \frac{19}{12}\pi)$ and $\mathbf{x}_4 = (7.6,\varphi)$ (corresponding to a de Sitter with 7.6 $e$-folds) with $q \ell = 1.6$. In the right hand column, we compare these four-point functions with their tree-level approximations, taken by expanding $F_3$ to $\cO(\g^2)$. The tree-level approximation is seen to match the exact answer away from coincident points.}
    \label{fig:comparisoncPSWC}
\end{figure}

\begin{figure}[htbp]
    \centering
     \begin{tabular}{cc}
     \includegraphics[width=0.47\linewidth]{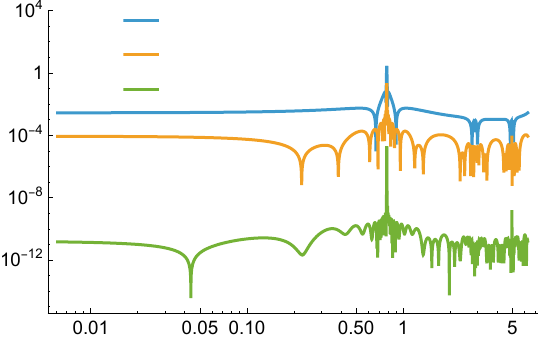} &
    \includegraphics[width=0.47\linewidth]{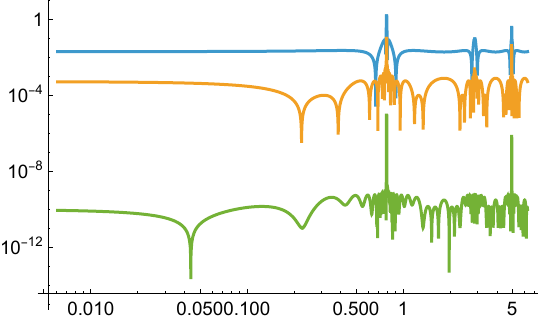}\\
    \includegraphics[width=0.47\linewidth]{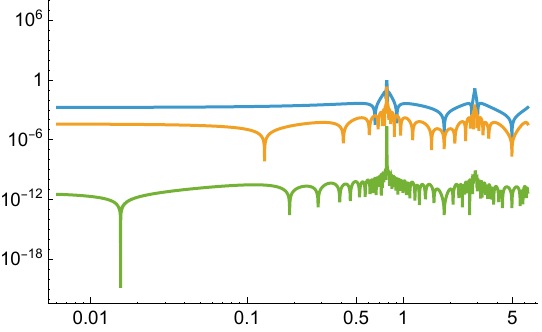}
    &\includegraphics[width=0.47\linewidth]{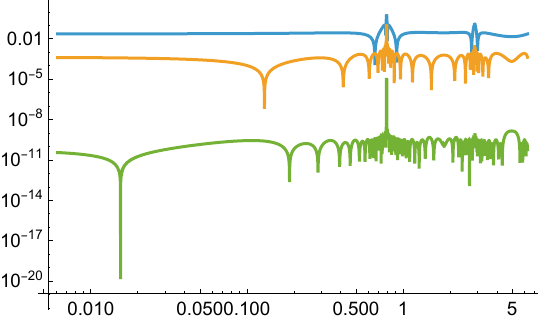}
    \end{tabular}
    \put(-245,-130){$\varphi$}
    \put(-475,145){$\lvert F_1\rvert$}
    \put(-255,145){$\left\lvert \tfrac{F_1}{F_1^{\tn{tree}}}\right\rvert$}
     \put(-475,-10){$\lvert F_3\rvert$}
    \put(-255,-10){$\left\lvert \tfrac{F_3}{F_3^{\tn{tree}}}\right\rvert$}
    \put(-10,-130){$\varphi$}
    \put(-395,134){$\g=0.9$}
    \put(-395,120){$\g=0.99$}
    \put(-395,106){$\g=0.999$}
    \caption{Log-log plot of the late time profile of the four-point functions $F_1$ and $F_3$ given in \eqref{eq:correlators-a} and \eqref{eq:correlators-c}, with the exchanged particles lying in the principal series. In the coordinates \eqref{eq:globalstandard}, the insertion points are at $\mathbf{x}_1=(7.6,\frac{\pi}{4})$ $\mathbf{x}_2=(7.6,\frac{11}{12}\pi)$, $\mathbf{x}_3 = (7.6, \frac{19}{12}\pi)$ and $\mathbf{x}_4 = (7.6,\varphi)$ (corresponding to a de Sitter with 7.6 $e$-folds) with $q \ell = 0.6$. In the right hand column, we compare these four-point functions with their tree-level approximations, taken by expanding $F_3$ to $\cO(\g^2)$. For these values of $\g$ (near 1), $\Delta_0$ lies in the complementary series while $\Delta_\g$ lies in the principal series, so the ratio displays a stark difference between the functions. }
    \label{fig:comparisoncPS}
\end{figure}

In figure \ref{fig:comparisoncCSWC} we plot examples of the the four-point functions $F_1$ and $F_3$ (normalized by the exact two-point functions) for values of $\g$ that are amenable to perturbation theory and for values of $\Delta_v$ in the complementary series. In the right hand panel, we compare these functions to the tree-level approximations and find great agreement. If we crank the coupling $\g$ higher, we find the results of figure \ref{fig:comparisoncCS}, which is qualitatively very similar, but where we see strong deviations from the tree level behavior. 

In figure \ref{fig:comparisoncPSWC}, we compute the four point function at weak coupling for values of $\Delta_\g$ in the principal series. Here we see the oscillatory behavior that signals the massive exchange. Comparing with figure \ref{fig:Q2RatioPS}, the oscillatory signal is somewhat more stark, particularly near coincident point limits of the correlator. Again, the tree level approximation matches the exact answer for these low values of the coupling $\g$.

In figure \ref{fig:comparisoncPS} we crank up the coupling $\g$ very close to one. We choose a value of $q\ell$ such that the uncorrected mass $\Delta_0$ lies in the complementary series, whereas the full $\Delta_\g$ lies well within the principal series. Here we see a very obvious oscillatory pattern stemming from the massive exchange, and we observe the failure of the perturbative representation of the correlator, which is expected for these values of the coupling. 

From this analysis it is clear that exact results, such as the ones presented here, can give us a precise way to understand where and how to control the perturbative picture in de Sitter. 

We conclude this paper by stressing that the results presented here provide general lessons for interacting quantum field theories in de Sitter spacetime. In particular, we hope its clear that loop corrections to correlation functions are not suppressed by large-distance or low-momentum expansions, which is pathognomonic of UV/IR mixing, similarly to how massive fields in AdS leave imprints visible at the AdS boundary. Furthermore, contrary to the flat space case, the large mass regime fails to render the interactions ultra-local,  signaling that a massive exchange would \emph{not} be captured in general by a tower of irrelevant operators. 

We hope that the results of this paper will prove useful to those hoping to test out ideas about correlation functions at the late time surface in de Sitter. These exact four-point functions should be viewed as exact solutions to the cosmological bootstrap \citep{Arkani-Hamed:2018kmz}. What they reveal more generally is up to the community to determine.

%%%%%%%%%%%%%%%%%%%%%%%%%%%%%%%%%%%%%%%%%%%%%%%%%%%%%%%%%%%%%%%%%%%%%%%%%%%%%%%%%%%%%%%%
\section*{Acknowledgments}
%%%%%%%%%%%%%%%%%%%%%%%%%%%%%%%%%%%%%%%%%%%%%%%%%%%%%%%%%%%%%%%%%%%%%%%%%%%%%%%%%%%%%%%%
The authors would like to thank Dionysios Anninos, Gui Pimentel, Priyesh Chakraborty for insightful discussions.  TA, PP and ARF are supported by UKRI Future Leaders Fellowship ``The materials approach to quantum spacetime'' under reference UKRI12474 (formerly MR/X034453/1). JG is funded under the EPSRC Grant 2895509 ``Matrix quantum mechanics and emergent spacetime.'' 

\appendix
%%%%%%%%%%%%%%%%%%%%%%%%%%%%%%%%%%%%%%%%%%%
\section{Conventions} \label{ap:conventions}
%%%%%%%%%%%%%%%%%%%%%%%%%%%%%%%%%%%%%%%%%%%

%%%%%%%%%%%%%%%%%%%%%%%%%%%%%%%%%%%%%%%%%%%
\subsection{Spinor conventions}\label{ap:SpinorConventions}
%%%%%%%%%%%%%%%%%%%%%%%%%%%%%%%%%%%%%%%%%%%
 We work in 2-dimensional Euclidean spacetime and follow the conventions of \citep{Freedman:2012zz, Green:2012pqa}. Tangent frame indices will be denoted with Latin $a,b,c,\dots$, or hatted Greek $\hat{\mu}, \hat{\nu},\dots$ letters. We will denote the frame field or zweibein by $e_\mu^a$, with the standard relation: 
\begin{equation}
g_{\mu\nu}=e^a_\mu e^b_\nu\, \delta_{ab}~,\qquad\qquad g^{\mu\nu}=e_a^\mu e_b^\nu\, \delta^{ab}~.
\end{equation}
Greek indices are raised and lowered by $g^{\mu\nu}$ and $g_{\mu\nu}$ respectively, and latin indices are raised and lowered by $\delta^{ab}$ and $\delta_{ab}$ respectively.

We take as our Clifford matrices
\begin{equation}\label{eq:localframegamma}
\gamma^{\hat{1}}=\sigma^1~,\quad\quad \gamma^{\hat{2}}=\sigma^2~, \qquad\qquad \gamma^\mu\equiv e^\mu_a \gamma^a~,
\end{equation}
which satisfy 
\begin{equation}\label{eq:clifford}
\{\gamma^\mu,\gamma^\nu\}=2g^{\mu \nu}\,\mathds{1}_{2\times 2}~.
\end{equation}

We will also define the following quantities
\begin{equation}
\gamma^{ab}\equiv\frac{1}{2}\left[\gamma^a, \gamma^b\right]~, \qquad\qquad
\gamma_*\equiv -i\gamma_{\hat{1}}\gamma_{\hat{2}}= \sigma^3~,
\end{equation}
which allow us to write the spinor covariant derivative: 
\begin{equation}
 \nabla_\mu\Psi\equiv \left(\partial_\mu +\frac{1}{4}\omega_{\mu a b}\gamma^{ab}\right)\Psi~,
\end{equation}
where the spin-connection is obtained from the zweibein as follows: 
\begin{equation}
\omega_\mu^{~~~~~~~a b}=\frac{1}{2}e^{\nu a}\left(\partial_\mu e_\nu^b-\partial_\nu e_\mu^b\right)-\frac{1}{2}e^{\nu b}\left(\partial_\mu e_\nu^a-\partial_\nu e_\mu^a\right)-\frac{1}{2}e^{\rho a}e^{\sigma b}\left(\partial_\rho e_{\sigma c}-\partial_\sigma e_{\rho c}\right)e^c_\mu~.\label{eq:spincon}
\end{equation}

To go to Lorentzian signature, starting from the Euclidean picture above, we make the following changes: 
\begin{equation}
x^2\rightarrow i x^0           
\end{equation}
along with the following slight modification of the Clifford algebra: 
\begin{equation}\label{eq:lorentzianclifford}
\gamma^{\hat{0}}=i\sigma^2~,\quad\quad \gamma^{\hat{1}}=\sigma^1~,\qquad\qquad \gamma_*\equiv -\gamma_{\hat{0}}\gamma_{\hat{1}}= \sigma^3~,
\end{equation}
where Latin or hatted Greek indices are now lowered using the Minkowski metric $\eta_{ab}$.
In Euclidean signature, the spinors $\bar\Psi$ and $\Psi$ are independent, however, in Lorentzian they are related as follows: 
\begin{equation}
\bar\Psi\equiv i\Psi^\dagger \gamma^{\hat{0}}~.
\end{equation}

%%%%%%%%%%%%%%%%%%%%%%%%%%%%%%%%%%%%%%%%%%%
\subsection{Geometry conventions}\label{ap:Geometry}
%%%%%%%%%%%%%%%%%%%%%%%%%%%%%%%%%%%%%%%%%%%

In this appendix we collect a few definitional formulas on the $S^2$. If we let $\vec{\mathbf{r}}$ denote a vector in $\mathbb{R}^3$, then the $S^2$ is the embedding surface satisfying: 
\begin{equation}
\vec{\mathbf{r}}\cdot{\vec{\mathbf{r}}}=\ell^2~,
\end{equation} 
with $\ell$ denoting the sphere's radius. The geodesic distance between any two points on the sphere $\ell \Theta_{\mathbf{x}\mathbf{y}}$ can be expressed in terms of the following embedding space quantities:
\begin{equation}
\cos\Theta_{\mathbf{x}\mathbf{y}}\equiv \frac{\vec{\mathbf{r}}_\mathbf{x}\cdot\vec{\mathbf{r}}_\mathbf{y}}{\ell^2}~, 
\end{equation}
although it is more convenient to work with the following \emph{chordal distance}:
\begin{equation}
    u^E_{\mathbf{x}\mathbf{y}}\equiv\frac{\left(\vec{\mathbf{r}}_\mathbf{x}-\vec{\mathbf{r}}_\mathbf{y}\right)\cdot \left(\vec{\mathbf{r}}_\mathbf{x}-\vec{\mathbf{r}}_\mathbf{y}\right)}{2\ell^2}=1-\cos\Theta_{\mathbf{x}\mathbf{y}}= 2\sin^2\frac{\Theta_{\mathbf{x}\mathbf{y}}}{2}~,
\end{equation}
since it vanishes at short distances. 

Continuing de Lorentzian de Sitter is achieved by working with an embedding surface in $\mathbb{R}^{1,2}$ rather than one in $\mathbb{R}^3$. Namely, the Lorentzian continuation of the sphere is the embedding surface satisfying:
\begin{equation}
    \eta_{MN} X^M X^N=\ell^2~,\qquad M,N=0,1,2. 
\end{equation}
and
\begin{equation}
    \eta=\text{diag}(-1,1,1)~.
\end{equation}
It is not hard to guess that the Lorentzian version of the chordal distance is 
\begin{equation}
    u^L_{\mathbf{x}\mathbf{y}}\equiv \frac{\eta_{MN}(X^M-Y^M)(X^N-Y^N)}{2\ell^2}~.
\end{equation}

%%%%%%%%%%%%%%%%%%%%%%%%%%%%%%%%%%%%%%%%%%%
\subsubsection{Stereographic coordinates on the \texorpdfstring{$S^2$}{S2}}\label{ap:stereo}
%%%%%%%%%%%%%%%%%%%%%%%%%%%%%%%%%%%%%%%%%%%
Throughout the paper, we will be agnostic about which coordinates we put on the sphere. However for some purposes it will be useful to work in stereographic coordinates:
\begin{equation}
\vec{\mathbf{r}} = \frac{2\ell^2}{\ell^2 +\mathbf{x}\cdot \mathbf{x}} \left( x^1, x^2,\pm\frac{\ell^2-\mathbf{x}\cdot \mathbf{x}}{2\ell}\right)~,
\label{coordstereoap}
\end{equation}
where $\mathbf{x} = (x^1,x^2) \in \mathbb{R}^2$ and the choice of $\pm$ in \eqref{coordstereoap} determines whether the origin corresponds to the south or north pole. In these coordinates, our metric is: 
\begin{equation}
\dd s^2= \frac{4 \ell^4\dd\mathbf{x}\cdot \dd \mathbf{x}}{(\ell^2+ \mathbf{x}\cdot \mathbf{x})^2}\equiv \Omega(\mathbf{x})^2\dd\mathbf{x}\cdot \dd \mathbf{x}~,
\end{equation}
from which we can read off the conformal factor $\Omega(\mathbf{x})=\frac{2 \ell^2}{(\ell^2+ \mathbf{x}\cdot \mathbf{x})}$. In stereographic coordinates, the zweibein are very easy to express: 
\begin{equation}\label{eq:zweibeinap}
e_\mu^a=\Omega(\mathbf{x})\,\delta^a_\mu~,\qquad\qquad e^\mu_a=\Omega(\mathbf{x})^{-1}\delta_a^\mu~.
\end{equation}
as well as the chordal distance: 
\begin{equation}
    u^E_{\mathbf{x}\mathbf{y}}=\frac{2\ell^2(\mathbf{x}-\mathbf{y})\cdot (\mathbf{x}-\mathbf{y})}{(\ell^2+\mathbf{x}\cdot\mathbf{x})(\ell^2+\mathbf{y}\cdot\mathbf{y})}=\frac{\Omega(\mathbf{x})\Omega(\mathbf{y})}{2\ell^2}(\mathbf{x}-\mathbf{y})^2~.\label{eq:udefstereo}
\end{equation}
In these coordinates the solution to the free Dirac equation \eqref{eq:diraceq} is: 
\begin{equation}
S(\mathbf{x},\mathbf{y})_{\alpha}^{~\,\,\,\beta}=\frac{\Omega(\mathbf{x})^{\frac{1}{2}}\Omega(\mathbf{y})^{\frac{1}{2}}}{4\pi\ell^2\,  u^E_{\mathbf{x}\mathbf{y}}}(\mathbf{x}-\mathbf{y})\cdot\mathbf{\sigma}_{\alpha}^{~\,\,\,\beta} ~.\label{eq:diracstereo}
\end{equation}
If we define complex coordinates $z_\mathbf{x}\equiv{x}^1+i {x}^2$~, $\bar{z}_\mathbf{x}\equiv{x}^1-i {x}^2$, then this matrix takes a particularly simple form: 
\begin{equation}
S(\mathbf{x},\mathbf{y})_{\alpha}^{~\,\,\,\beta}=\frac{1}{2\pi\Omega(\mathbf{x})^{\frac{1}{2}}\Omega(\mathbf{y})^{\frac{1}{2}}}\begin{pmatrix}0 &\frac{1}{z_\mathbf{x}-z_\mathbf{y}}\\\frac{1}{\bar z_\mathbf{x}-\bar z_\mathbf{y}} &0\end{pmatrix}_{\alpha}^{~\,\,\,\,\,\,\,\,\,\,\,\beta} ~.\label{eq:diracstereo2}
\end{equation}
A better way to write this expression that allows us to identify the conformal dimension of the free fermion theory is the following: 
\begin{equation}
S(\mathbf{x},\mathbf{y})_{\alpha}^{~\,\,\,\beta}=\frac{1}{4\pi\ell \left(\frac{u^E_{\mathbf{x}\mathbf{y}}}{2}\right)^{\frac{1}{2}}}\begin{pmatrix}0 &\frac{\bar z_\mathbf{x}-\bar z_\mathbf{y}}{| z_\mathbf{x}- z_\mathbf{y}|}\\\frac{z_\mathbf{x}-z_\mathbf{y}}{|z_\mathbf{x}-z_\mathbf{y}|} &0\end{pmatrix}_{\alpha}^{~\,\,\,\,\,\,\,\,\,\,\,\beta} ~,\label{eq:diracstereo3}
\end{equation}
and we can read off the conformal dimension of $1/2$ from the power of $u_{\mathbf{x}\mathbf{y}}^E$ in the denominator.
%%%%%%%%%%%%%%%%%%%%%%%%%%%%%%%%%%%%%%%%%%%
\subsubsection{Lorentzian planar coordinates}\label{ap:planar}
%%%%%%%%%%%%%%%%%%%%%%%%%%%%%%%%%%%%%%%%%%%

In Lorentzian signature one often uses the following embedding: 
\begin{equation}
    X^0=\frac{\eta^2-x^2-\ell^2}{2\eta}~,\qquad X^1=\frac{\ell x}{\eta}~,\qquad X^2=\frac{\eta^2-x^2+\ell^2}{2\eta}~,
\end{equation}
with $\eta\in (-\infty,0)$ and $x\in \mathbb{R}$~. In these coordinates the metric is conformally flat, just as we had with the stereographic coordinates on the $S^2$: 
\begin{equation}
    \dd s^2=\frac{\ell^2}{\eta^2}\left(-\dd\eta^2+\dd x^2\right)=\upsilon(\mathbf{x})^2\left(-\dd\eta^2+\dd x^2\right)
\end{equation}
where we read off the conformal factor $\upsilon(\mathbf{x})\equiv-\frac{\ell}{\eta}$~. These coordinates cover half of the de Sitter Penrose diagram and are therefore not adapted for global questions.
In these coordinates the chordal distance between $\mathbf{x}=(\eta, x)$ and $\mathbf{y}=(\eta',y)$ becomes
\begin{equation}
    u^L_{\mathbf{x}\mathbf{y}}=\frac{(x-y)^2-(\eta-\eta')^2}{2\eta \,\eta'}~.
\end{equation}
We can obtain the standard FRW coordinates for de Sitter by taking $\eta\rightarrow -\ell e^{-t/\ell}$, which yields the metric: 
\begin{equation}
    \dd s^2=-\dd t^2+e^{2\frac{t}{\ell}}\dd x^2~,
\end{equation}
and the following invariant distance:
\begin{equation}
    u^L_{\mathbf{x}\mathbf{y}}=-2\sinh^2\left(\frac{t-t'}{2\ell}\right)+e^{\frac{t+t'}{\ell}}\frac{(x-y)^2}{2\ell^2}~.\label{eq:frwinvdist}
\end{equation}
In planar coordinates we may write the solution to the free Dirac equation exactly analogously to \eqref{eq:diracstereo}: 
\begin{equation}
S(\mathbf{x},\mathbf{y})_{\alpha}^{~\,\,\,\beta}=\frac{\upsilon(\mathbf{x})^{\frac{1}{2}}\upsilon(\mathbf{y})^{\frac{1}{2}}}{4\pi\ell^2\,  u^L_{\mathbf{x}\mathbf{y}}}(\mathbf{x}-\mathbf{y})^\mu\left(\gamma_{\hat{\mu}}\right)_{\alpha}^{~\,\,\,\beta} ~,
\end{equation}
where recall from \eqref{eq:lorentzianclifford} that in Lorentzian:
\begin{equation}
\gamma_{\hat{0}}=-i\sigma^2~,\quad\quad \gamma_{\hat{1}}=\sigma^1~.
\end{equation}
This can be expressed in the following simple form: 
\begin{equation}
S(\mathbf{x},\mathbf{y})_{\alpha}^{~\,\,\,\beta}=\frac{1}{2\pi\upsilon(\mathbf{x})^{\frac{1}{2}}\upsilon(\mathbf{y})^{\frac{1}{2}}}\begin{pmatrix}0 &\frac{1}{(x-y)+(\eta-\eta')}\\\frac{1}{(x-y)-(\eta-\eta')} &0\end{pmatrix}_{\alpha}^{~\,\,\,\,\,\,\,\,\,\,\,\beta} ~.\label{eq:diracplanar2}
\end{equation}
These coordinates do not cover all of de Sitter, but they will be useful for understanding the behavior of correlation functions at long distances on the late time slice. Readers wishing to port our expressions to global or any other choice of coordinates should not find it difficult to do so.

%%%%%%%%%%%%%%%%%%%%%%%%%%%%%%%%%%%%%%%%%%%
\subsubsection{Lorentzian global coordinates}\label{ap:global}
%%%%%%%%%%%%%%%%%%%%%%%%%%%%%%%%%%%%%%%%%%%
Lorentzian signature de Sitter space also admits a global coordinate system. The embedding solution can be written as: 
\begin{equation}
    X^0=-\ell\cot T~,\qquad X^1=-\ell\cos\varphi\,\csc T~,\qquad X^2=-\ell\sin\varphi\,\csc T~,
\end{equation}
with $T\in (-\pi,0)$ and $\varphi\in [0,2\pi)$~. In these coordinates the metric is conformally a cylinder: 
\begin{equation}
    \frac{\dd s^2}{\ell^2}=\frac{-\dd T^2+\dd \varphi^2}{\sin^2 T}~.
\end{equation}
In these coordinates the chordal distance between $\mathbf{x}=(T, \varphi)$ and $\mathbf{y}=(T',\varphi')$ becomes
\begin{equation}
u^L_{\mathbf{x}\mathbf{y}}=-2\frac{\sin\left(\frac{(T-T')+(\varphi-\varphi')}{2}\right)\sin\left(\frac{(T-T')-(\varphi-\varphi')}{2}\right)}{\sin T \,\sin T'}~.\label{ap:cordalgolbal}
\end{equation}
The zweibeine are very easy to express in these coordinates: 
\begin{equation}\label{eq:zweibeinglobalap}
e_\mu^a=-\frac{\ell}{\sin T}\,\delta^a_\mu~,\qquad\qquad e^\mu_a=-\frac{\sin T}{\ell}\delta_a^\mu~.
\end{equation}

And the fermion two-point function in this frame is:  
\begin{equation}
S(\mathbf{x},\mathbf{y})_{\alpha}^{~\,\,\,\beta}=\frac{1}{4\pi\ell(-\sin T)^{\frac{1}{2}}(-\sin T')^{\frac{1}{2}}}\begin{pmatrix}0 &\frac{1}{\sin\left(\frac{(T-T')-(\varphi-\varphi')}{2}\right)}\\\frac{1}{\sin\left(\frac{(T-T')+(\varphi-\varphi')}{2}\right)} &0\end{pmatrix}_{\alpha}^{~\,\,\,\,\,\,\,\,\,\,\,\beta} ~.\label{eq:diractwopointglobal}
\end{equation}

Finally, we remark that we can go from these conformal coordinates to the standard global coordinates on de Sitter by identifying: 
\begin{equation}
e^\tau = -\cot \frac{T}{2}~,\qquad \tau \in \mathbb{R}~,\label{ap:efoldident}
\end{equation}
which produces the metric
\begin{equation}
    \frac{\dd s^2}{\ell^2}=-\dd \tau^2+\cosh^2\tau\,\dd \varphi^2~. \label{eq:globalstandard}
\end{equation}
In these coordinates,  the chordal distance is given by:
\begin{equation}
u^L_{\mathbf{x}\mathbf{y}}=1+\sinh\tau\sinh\tau'-\cosh\tau\cosh\tau'\cos(\varphi-\varphi')~.\label{ap:cordalgolbal2}
\end{equation}

%%%%%%%%%%%%%%%%%%%%%%%%%%%%%%%%%%%%%%%%%%%%%%%%%%%%%%%%%%%%%%%%%
\section{Derivation of the various generating functionals}
\label{app:genfunc}
%%%%%%%%%%%%%%%%%%%%%%%%%%%%%%%%%%%%%%%%%%%%%%%%%%%%%%%%%%%%%%%%%
%%%%%%%%%%%%%%%%%%%%%%%%%%%%%%%%%%%%%%%%%%%%%%%%%%%%%%%%%%%%%%%%%
\subsection{Thirring model}
\label{app:Thirgenfunc}
%%%%%%%%%%%%%%%%%%%%%%%%%%%%%%%%%%%%%%%%%%%%%%%%%%%%%%%%%%%%%%%%%
To set notation, we start by deriving the generating functional of the classic Thirring model \citep{Thirring:1958in} on the $S^2$. Many of our steps apply on a general closed manifold $\cM$, but we will not keep track of any possible subtleties, reader beware. The Euclidean action of the Thirring model is
\begin{equation}
    S_{\tn{T}}\left[\bar{\chi},\chi \right] = \int_{S^2} \dd^2 x \sqrt{g} \left[\bar{\chi}\slashed{\nabla}\chi + \frac{\lambda_{\rm T}}{2} \left(\bar{\chi}\gamma^\mu \chi \right)\left(\bar{\chi}\gamma_\mu \chi \right) \right] \, ,
    \label{def:PureThirring}
\end{equation}
where $\chi(\mathbf{x})$ is a Dirac fermion. The coupling constant $\lambda_{\rm T} \in \mathbb{R}$ is dimensionless, meaning the theory is conformal at the classical level. It is well known that this theory, at least in flat space, is integrable \citep{Furuya:1982fh,Coleman:1974bu}. It turns out that the same holds for the $S^2$, providing yet another instance of a solvable theory that can be analytically continued to a fixed de Sitter background \citep{Anninos:2024fty, Aguilera-Damia:2026dbk,Galati:2026btt}. 

The theory is invariant under two global $U(1)$ symmetries 
\begin{align}
    U(1)_{\tn{V}}&: \quad \chi(\mathbf{x})\to h\chi(\mathbf{x}) \, , \qquad &&\bar{\chi}(\mathbf{x}) \to \bar{\chi}(\mathbf{x})h^{-1}\, , \qquad h =e^{i\alpha} \in U(1) \\ 
    U(1)_{\tn{A}}&: \quad \chi(\mathbf{x})\to e^{i \beta \gamma_*}\chi(\mathbf{x})\, , \qquad &&\bar{\chi}(\mathbf{x})\to \bar{\chi}(\mathbf{x}) e^{i\beta\gamma_*} \, ,
    \label{Thirring:Sym}
\end{align}
and gauging the $U(1)_{\tn{V}}$ famously results in an anomaly for $U(1)_{\tn{A}}$ \citep{Fujikawa:1979ay}, which we will make use of further down. The main object of interest is the generating functional of the theory defined by 
\begin{equation}
  e^{W_{\rm T}\left[\bar{\theta},\theta \right]}= \int D \bar{\chi} D\chi \, e^{-S_{\tn{T}}[\bar{\chi},\chi]+ \int_{S^2}\dd^2 x \sqrt{g}\left(\bar{\theta}\chi + \bar{\chi}\theta \right)} \, ,
    \label{def:ThirringPF}
\end{equation}
where we have introduced fermionic sources $\bar{\theta},\theta$ which allow us to obtain the corresponding correlation functions via the equivalent of \eqref{eq:connectedcorrelators}.
In order to compute the generating functional \eqref{def:ThirringPF} we start by performing a Hubbard-Stratonovich transformation, namely\footnote{The equivalence before and after the Hubbard-Stratonovich transformation is up to an overall constant, which we will drop since it will not affect the computation of correlation functions.} 
\begin{equation}
    e^{W_{\rm T}\left[\bar{\theta},\theta \right]} = \int D \bar{\chi}D \chi D \cB_\mu \, \exp\left[-\int_{S^2} \dd^2 x \sqrt{g} \left(\bar{\chi}\gamma^\mu\left(\nabla_\mu + i{\lambda_{\rm T}^\frac{1}{2}} \cB_\mu \right)\chi - \bar{\theta}\chi - \bar{\chi}\theta + \frac{1}{2} \cB_\mu \cB^\mu\right) \right] \, .
    \label{Thirring:HS1stAction}
\end{equation}
We have removed the four-fermion interaction at the expense of introducing a non-dynamical background field $\cB_\mu$. To fully parametrize this background field, we will employ a Hodge decomposition: 
\begin{equation}
    \cB_\mu(\mathbf{x}) = \epsilon_{\mu \nu} \partial^\nu \varphi(\mathbf{x}) - \partial_\mu \alpha(\mathbf{x}) \, , 
    \label{eq:ThirringBParam}
\end{equation} 
but we must exercise care in path integrating over these fields. Neither $\alpha(\mathbf{x})$ nor $\varphi(\mathbf{x})$ have zero-modes, since constant shifts of these fields result in the same field configuration. Hence $\alpha$ and $\varphi$ are not local fields in their own right. Note moreover, that $\cB_\mu$ is \emph{not} a gauge field, so $\alpha$ represents honest field configurations that must be integrated over. 

The advantage of this approach is that the fermion kinetic term can be dealt with in a similar way as in the Schwinger model \citep{Schwinger:1962tp}, meaning we can leverage the axial anomaly to compute the path integral in its entirety \citep{Roskies:1980jh,Anninos:2024fty}. Consider the following field redefinition: 
\begin{equation}
    \chi(\mathbf{x}) \rightarrow e^{i\omega(\mathbf{x})+ i\beta(\mathbf{x})\gamma_*} \chi(\mathbf{x}) \, , \qquad \bar{\chi}(\mathbf{x}) \rightarrow \bar{\chi}(\mathbf{x})e^{-i\omega(\mathbf{x})+i \beta(\mathbf{x})\gamma_*} \, .
    \label{Thirring:FermRot}
\end{equation}
whereby the action (not including sources) shifts by 
\begin{equation}
    S_{\rm T}\rightarrow S_{\rm T}-\int_{S^2}\dd^2x\sqrt{g}\,\left[\bar{\chi}\gamma^\mu\chi\right](\epsilon_{\mu\nu}\partial^\nu\beta-i\partial_\mu\omega)~.\label{eq:thirringactionshift}
\end{equation}
Since the axial symmetry is anomalous in the presence of a background gauge field $\cA_\mu\equiv \lambda_{\rm T}^\frac{1}{2} \cB_\mu$, the measure also transforms, and its transformation is given by \citep{Roskies:1980jh}: 
\begin{equation}
    D \bar{\chi}D\chi \rightarrow D \bar{\chi}D\chi \exp\left[ + \frac{i}{2\pi}\int\dd^2 x \sqrt{g} \left(\beta(\mathbf{x})\epsilon^{\mu \nu}\cF_{\mu \nu} - i \beta(\mathbf{x})\nabla^2 \beta(\mathbf{x}) \right)\right] \, ,\label{eq:anomaly}
\end{equation}
where $\cF_{\mu \nu}=\partial_\mu\cA_\nu-\partial_\nu\cA_\mu= \lambda_{\rm T}^\frac{1}{2}\left(\partial_\mu\cB_\nu-\partial_\nu\cB_\mu\right) $. Taken together we have
\begin{multline}
     e^{W_{\rm T}\left[\bar{\theta},\theta \right]}= \int {D \bar{\chi} D{\chi} } D\varphi D\alpha\, J_{\varphi,\alpha}\,e^{-\int_{S^2}\dd^2 x \sqrt{g}\left[\bar{\chi}\, \gamma^\mu \left( \nabla_\mu+\epsilon_{\mu\nu}\partial^\nu\left(i\lambda_{\rm T}^{\frac{1}{2}}\varphi-\beta\right)-i\partial_\mu\left(\lambda_{\rm T}^{\frac{1}{2}}\alpha-\omega\right)\right)\chi+ \frac{1}{2} \cB_\mu \cB^\mu\right]} \\\times e^{\int_{S^2}\dd^2 x \sqrt{g}\left[\frac{i}{2\pi}\left(\beta(\mathbf{x})\epsilon^{\mu \nu}\cF_{\mu \nu} - i \beta(\mathbf{x})\nabla^2 \beta(\mathbf{x}) \right)+\left({\bar{\theta}}e^{i\omega+i\beta\gamma_*}\chi + \bar{\chi}e^{-i\omega+i\beta\gamma_*}{\theta}\right)\right]}  \, .
\end{multline}
where $J_{\varphi,\alpha}$ is the Jacobian arising from the parametrization \eqref{eq:ThirringBParam} given by
\begin{equation}\label{jacT}
J_{\varphi,\alpha} = {\left|{\det}'\, \partial_\mu | \times | {\det}'\, \epsilon_{\mu\nu} \partial^\nu \right|} \equiv {\det}' \left(-\nabla^2\right)~,
\end{equation}
where the prime denotes that the determinants do not include the zero-mode. This quantity is a number, independent of the fields, and will play no role in what follows. 
Now we note that the choice
\begin{equation}
    \beta(\mathbf{x}) = i \lambda_{\rm T}^{\frac{1}{2}}\varphi(\mathbf{x}) \, ,\qquad\qquad \omega(\mathbf{x}) = \lambda_{\rm T}^{\frac{1}{2}}\alpha(\mathbf{x}) ~,
\end{equation}
effectively removes the interaction between the fermion and the background vector field, as in \citep{Furuya:1982fh}. The generating functional can now be expressed as:
\begin{equation}
   e^{W_{\rm T}\left[\bar{\theta},\theta \right]}= {\det}' \left(-\nabla^2\right)\int {D \bar{\chi} D{\chi} } D\varphi D\alpha\, e^{-\int_{S^2} \dd^2 x \sqrt{g} \bar{\chi}\slashed{\nabla}\chi+ \int_{S^2}\dd^2 x \sqrt{g}\left(\hat{\bar{\theta}}\chi + \bar{\chi}\hat{\theta}\right)} e^{-S\left[\varphi,\alpha \right]} \, ,
\end{equation}
where we have also introduced the rotated sources 
\begin{equation}
    \hat{\theta}(\mathbf{x}) = e^{-i \lambda_{\rm T}^{\frac{1}{2}}\alpha(\mathbf{x}) - \lambda_{\rm T}^{\frac{1}{2}}\varphi(\mathbf{x})\gamma_*} \theta(\mathbf{x}) \, , \qquad
    \hat{\bar{\theta}}(\mathbf{x}) = \bar{\theta}(\mathbf{x})e^{i \lambda_{\rm T}^{\frac{1}{2}}\alpha(\mathbf{x}) - \lambda_{\rm T}^{\frac{1}{2}}\varphi(\mathbf{x})\gamma_*} \, ,
    \label{def:RotSourcesThirring}
\end{equation}
for notational simplicity.
The effective action for the scalar fields $\varphi(\mathbf{x}),\alpha(\mathbf{x})$ is obtained by combining the quadratic term in $\cB_\mu$ with the shift arising from the anomaly. After some algebra, we find: 
\begin{equation}
    S\left[\varphi,\alpha \right] = \frac{1}{2}\int_{S^2}\dd^2 x \sqrt{g} \left[\left(1+\frac{\lambda_{\rm T}}{\pi}\right)\partial_\mu\,\varphi\partial^\mu\varphi+\partial_\mu\alpha\,\partial^\mu\alpha  \right] \, ,
    \label{Thirring:SeffPalpha}
\end{equation}
where  we note that in order to have a suppressed Euclidean action we require $\lambda_{\rm T} > -\pi$ as first observed by Coleman \citep{Coleman:1974bu}. 
We are now free to integrate out the fermions $\chi$ and $\bar\chi$ leaving: 
\begin{equation}
   e^{W_{\rm T}\left[\bar{\theta},\theta \right]}= {\det}' \left(-\nabla^2\right)\det\left(\slashed{\nabla}\right) \int  D\varphi D\alpha\,e^{-S[\varphi,\alpha]+\int_{S^2}\dd^2 x\,\dd^2 y \sqrt{g_x}\sqrt{g_y}{\bar{\theta}}(\mathbf{x})\cT_{\rm T}(\mathbf{x},\mathbf{y}){\theta}(\mathbf{y})} \, ,\label{eq:thirringwithdets}
\end{equation}
where we have defined the dressed propagator: 
\begin{equation}
     \cT_{\rm T}(\mathbf{x},\mathbf{y})\equiv e^{i \lambda_{\rm T}^{\frac{1}{2}}\alpha(\mathbf{x}) - \lambda_{\rm T}^{\frac{1}{2}}\varphi(\mathbf{x})\gamma_*}S(\mathbf{x},\mathbf{y})e^{-i \lambda_{\rm T}^{\frac{1}{2}}\alpha(\mathbf{y}) - \lambda_{\rm T}^{\frac{1}{2}}\varphi(\mathbf{y})\gamma_*}~, 
\end{equation}
and $S(\mathbf{x},\mathbf{y})$ is the standard Green's function for the Dirac operator on the $S^2$, satisfying: 
\begin{equation}
\slashed\nabla_{\mathbf{x}}S(\mathbf{x},\mathbf{y})=\frac{\delta(\mathbf{x}-\mathbf{y})}{\sqrt{g}}\mathds{1}_{2\times 2}~.\label{eq:diracpropagator}
\end{equation}
In what follows we will drop the determinants in \eqref{eq:thirringwithdets}, as they will drop out of all correlation functions. 

We will now massage the dressed propagator $\cT_{\rm T}$. Introducing the projectors 
\begin{equation}
    P_\pm\equiv\frac{1\pm\gamma_*}{2}~,
\end{equation}
we may equivalently write: 
\begin{multline}
    \cT_{\rm T}(\mathbf{x},\mathbf{y})= e^{i \lambda_{\rm T}^{\frac{1}{2}}\left(\alpha(\mathbf{x})-\alpha(\mathbf{y}) \right)}\\\times\sum_{\sigma=\pm}\left[ e^{-\sigma\lambda_{\rm T}^{\frac{1}{2}}\left(\varphi(\mathbf{x})+\varphi(\mathbf{y})\right)}P_\sigma\cdot S(\mathbf{x},\mathbf{y})\cdot P_\sigma+e^{\sigma\lambda_{\rm T}^{\frac{1}{2}}\left(\varphi(\mathbf{x})-\varphi(\mathbf{y})\right)}P_{-\sigma}\cdot S(\mathbf{x},\mathbf{y})\cdot P_{\sigma}\right]~.
\end{multline}
We now would like to show that, if $S(\mathbf{x},\mathbf{y})$ satisfies \eqref{eq:diracpropagator}, then $P_\sigma\cdot S(\mathbf{x},\mathbf{y})\cdot P_\sigma=0$ for both choices of $\sigma=\pm$. To show this, first recall that $\gamma_*$ anticommutes with all the Clifford matrices $\gamma^\mu$. Hence, if we multiply \eqref{eq:diracpropagator} on the left by $P_{-\sigma}$ and on the right by $P_{\sigma}$, we find, after anticommuting and recalling that the $P_\sigma$ are rank-1 projectors:
\begin{equation}
\slashed\nabla_{\mathbf{x}}\left(P_{\sigma}\cdot S(\mathbf{x},\mathbf{y})\cdot P_{\sigma}\right)=0~, \qquad \sigma=\pm. 
\end{equation}
Hence we deduce that these components of the propagator have no coincident point singularities, and we may set them to zero. 
On the other hand, if we multiply from the left and right by $P_{\sigma}$, we find
\begin{equation}
\slashed\nabla_{\mathbf{x}}\left(P_{-\sigma}\cdot S(\mathbf{x},\mathbf{y})\cdot P_{\sigma}\right)=\frac{\delta(\mathbf{x}-\mathbf{y})}{\sqrt{g}}P_{\sigma}~, \qquad \sigma=\pm, 
\end{equation}
as needed for the nonzero components of the propagator. Note that we have not needed to specify coordinates to demonstrate this identity. Additionally, because $\mathds{1}=P_\sigma+P_{-\sigma}$, following this, we deduce that: 
\begin{equation}
    S(\mathbf{x},\mathbf{y})=\sum_{\sigma=\pm}P_{-\sigma}\cdot S(\mathbf{x},\mathbf{y})\cdot P_{\sigma}~.\label{eq:fermicorridentity}
\end{equation}
Amassing all of the above, we find
\begin{equation}
   e^{W_{\rm T}\left[\bar{\theta},\theta \right]}=  \int  D\varphi D\alpha\,e^{-\frac{1}{2}\int_{S^2}\dd^2 x \sqrt{g} \left[\left(1+\frac{\lambda_{\rm T}}{\pi}\right)\partial_\mu\,\varphi\partial^\mu\varphi+\partial_\mu\alpha\,\partial^\mu\alpha  \right]+\int_{S^2}\dd^2 x\,\dd^2 y \sqrt{g_x}\sqrt{g_y}{\bar{\theta}}(\mathbf{x})\cT_{\rm T}(\mathbf{x},\mathbf{y}){\theta}(\mathbf{y})}~,\label{eq:thirringnodets}
\end{equation}
with
\begin{equation}
    \boxed{\cT_{\rm T}(\mathbf{x},\mathbf{y})= e^{i \lambda_{\rm T}^{\frac{1}{2}}\left(\alpha(\mathbf{x})-\alpha(\mathbf{y}) \right)}\sum_{\sigma=\pm} e^{\sigma\lambda_{\rm T}^{\frac{1}{2}}\left(\varphi(\mathbf{x})-\varphi(\mathbf{y})\right)}P_{-\sigma}\cdot S(\mathbf{x},\mathbf{y})\cdot P_{\sigma}}~.
\end{equation}

%%%%%%%%%%%%%%%%%%%%%%%%%%%%%%%%%%%%%%%%%%%%%%%%%%%%%%%%%%%%%%%%%
\subsubsection{Two-point functions}
\label{app:Thir2pt}
%%%%%%%%%%%%%%%%%%%%%%%%%%%%%%%%%%%%%%%%%%%%%%%%%%%%%%%%%%%%%%%%%
We start with the two-point function: 
\begin{align}
\left\langle\bar\chi^{\alpha}(\mathbf{x})\chi_{\beta}(\mathbf{y})\right\rangle_c   &=-\left.\frac{\delta^2W_{\rm T}\left[\bar\theta,\theta\right]}{\delta\theta_{\alpha}(\mathbf{x})\delta\bar{\theta}^{\beta}(\mathbf{y})}\right\rvert_{\bar\theta,\theta=0}\nonumber\\&= \sum_{\sigma =\pm} \left\langle e^{i \lambda_{\rm T}^{\frac{1}{2}}\left(\alpha(\mathbf{x})-\alpha(\mathbf{y}) \right)+\sigma\lambda_{\rm T}^{\frac{1}{2}}\left(\varphi(\mathbf{x})-\varphi(\mathbf{y})\right)}\right\rangle \left(P_{-\sigma}\cdot S(\mathbf{x},\mathbf{y})\cdot P_{\sigma}\right)_{\beta}^{~\,\,\,\alpha} \, ,  
\end{align}
where we simply need to compute
\begin{multline}
    \left\langle e^{i \lambda_{\rm T}^{\frac{1}{2}}\left(\alpha(\mathbf{x})-\alpha(\mathbf{y}) \right)+\sigma\lambda_{\rm T}^{\frac{1}{2}}\left(\varphi(\mathbf{x})-\varphi(\mathbf{y})\right)}\right\rangle=\\e^{-W_{\rm T}[0,0]}\int  D\varphi D\alpha\,e^{-\frac{1}{2}\int_{S^2}\dd^2 w \sqrt{g} \left[\left(1+\frac{\lambda_{\rm T}}{\pi}\right)\partial_\mu\,\varphi\partial^\mu\varphi+\partial_\mu\alpha\,\partial^\mu\alpha -J_\alpha \alpha -J_\varphi \varphi  \right]}~,
\end{multline}
and we have introduced the following sources:
\begin{equation}
    J_\alpha(\mathbf{w})\equiv i \lambda_{\rm T} ^{\frac{1}{2}}\left[\frac{\delta(\mathbf{x}-\mathbf{w})}{\sqrt{g}}-\frac{\delta(\mathbf{y}-\mathbf{w})}{\sqrt{g}}\right]~,\qquad  J_\varphi(\mathbf{w})\equiv \sigma \lambda_{\rm T} ^{\frac{1}{2}}\left[\frac{\delta(\mathbf{x}-\mathbf{w})}{\sqrt{g}}-\frac{\delta(\mathbf{y}-\mathbf{w})}{\sqrt{g}}\right]~.
\end{equation}
To write the solutions, we first introduce the propagators $G^\alpha$ and $G^\varphi$ for the $\alpha$ and $\varphi$ fields. Recall that neither $\alpha$ nor $\varphi$ have a zero-mode, so their propagators satisfy the following modified equations
\begin{align}
-\nabla_\mathbf{x}^2G^{\alpha}(\mathbf{x},\mathbf{y})&=\frac{\delta(\mathbf{x}-\mathbf{y})}{\sqrt{g}}-\frac{1}{4\pi\ell^2}~,\\
-\left(1+\frac{\lambda_{\rm T}}{\pi}\right)\nabla_\mathbf{x}^2G^{\varphi}(\mathbf{x},\mathbf{y})&=\frac{\delta(\mathbf{x}-\mathbf{y})}{\sqrt{g}}-\frac{1}{4\pi\ell^2}~,
\end{align}
whose solutions on the $S^2$ are known
\begin{equation}
G^\alpha(\mathbf{x},\mathbf{y})=\left(1+\frac{\lambda_{\rm T}}{\pi}\right)G^{\varphi}(\mathbf{x},\mathbf{y})= \frac{-1}{4\pi}\left(1+\log\frac{u^E_{\mathbf{x}\mathbf{y}}}{2}\right)~.
\label{Thirring:GreensFunctions}
\end{equation}
Now we can write a formal expression for the correlation function of interest, which we obtained by simply completing squares: 
\begin{multline}
     \left\langle e^{i \lambda_{\rm T}^{\frac{1}{2}}\left(\alpha(\mathbf{x})-\alpha(\mathbf{y}) \right)+\sigma\lambda_{\rm T}^{\frac{1}{2}}\left(\varphi(\mathbf{x})-\varphi(\mathbf{y})\right)}\right\rangle\overset{?}{=}\\e^{\frac{1}{2}\int_{S^2\times S^2}\dd^2 w\,\dd^2 z \sqrt{g_w}\sqrt{g_z}\left[J_\alpha(\mathbf{w})G^{\alpha}(\mathbf{w},\mathbf{z})J_\alpha(\mathbf{z})+J_\varphi(\mathbf{w})G^{\varphi}(\mathbf{w},\mathbf{z})J_\varphi(\mathbf{z})\right]}~,
\end{multline}
however upon trying to evaluate this expression we find a coincident point divergence. We will regulate this divergence following \cref{app:regularization}, which the reader can consult for details. For these correlators the effect of our regularization amounts to simply deleting the divergences at coincident points by hand and we find
\begin{align}
    \cR_{2}(\mathbf{x},\mathbf{y})&\equiv \left\langle e^{i \lambda_{\rm T}^{\frac{1}{2}}\left(\alpha(\mathbf{x})-\alpha(\mathbf{y}) \right)+\sigma\lambda_{\rm T}^{\frac{1}{2}}\left(\varphi(\mathbf{x})-\varphi(\mathbf{y})\right)}\right\rangle_{\rm reg.}\nonumber\\&=e^{\lambda_{\rm T} G_\alpha(\mathbf{x},\mathbf{y})-\lambda_{\rm T}G_\varphi(\mathbf{x},\mathbf{y})}=\left(\frac{2 e^{-1}}{u_{\mathbf{x}\mathbf{y}}^E}\right)^{\frac{w^2}{4(1+w)}}~.\label{eq:r2exp}%e^{\frac{-\lambda_{\rm T}}{4\pi}\left(1+\log\frac{u^E_{\mathbf{x}\mathbf{y}}}{2}\right)+\frac{\lambda_{\rm T}}{4(\pi+\lambda_{\rm T})}\left(1+\log\frac{u^E_{\mathbf{x}\mathbf{y}}}{2}\right)}~,
\end{align}
where $w\equiv \frac{\lambda_{\rm T}}{\pi}$. Hence in the Thirring model: 
\begin{align}
 \left\langle\bar\chi^{\alpha}(\mathbf{x})\chi_{\beta}(\mathbf{y})\right\rangle_c &= S(\mathbf{x},\mathbf{y})_{\beta}^{~\,\,\,\alpha}\left(\frac{2 e^{-1}}{u_{\mathbf{x}\mathbf{y}}^E}\right)^{\frac{w^2}{4(1+w)}}~,\\&=\frac{{ e}^{-\frac{w^2}{4(1+w)}}}{4\pi\ell \left(\frac{u^E_{\mathbf{x}\mathbf{y}}}{2}\right)^{\frac{1}{2}+\frac{w^2}{4(1+w)}}}\begin{pmatrix}0 &\frac{\bar z_\mathbf{x}-\bar z_\mathbf{y}}{| z_\mathbf{x}- z_\mathbf{y}|}\\\frac{z_\mathbf{x}-z_\mathbf{y}}{|z_\mathbf{x}-z_\mathbf{y}|} &0\end{pmatrix}_{\alpha}^{~\,\,\,\,\,\,\,\,\,\,\,\beta} ~.
\end{align}

%%%%%%%%%%%%%%%%%%%%%%%%%%%%%%%%%%%%%%%%%%%%%%%%%%%%%%%%%%%%%%%%%
\subsubsection{Four-point functions}
\label{app:Thir4pt}
%%%%%%%%%%%%%%%%%%%%%%%%%%%%%%%%%%%%%%%%%%%%%%%%%%%%%%%%%%%%%%%%%
Proceeding to the next non-trivial correlation function, we compute:
\begin{align}
    &\langle \bar\chi^{\alpha}(\mathbf{x}_1)\chi_{\beta}(\mathbf{x}_2)\bar\chi^\gamma(\mathbf{x}_3)\chi_\delta(\mathbf{x}_4)\rangle_c=\left.\frac{\delta^4W_{\rm T}\left[\bar\theta,\theta\right]}{\delta\theta_{\alpha}(\mathbf{x}_1)\delta\bar{\theta}^{\beta}(\mathbf{x}_2)\delta\theta_{\gamma}(\mathbf{x}_3)\delta\bar{\theta}^{\delta}(\mathbf{x}_4)}\right\rvert_{\bar\theta,\theta=0}\nonumber\\
    &=\sum_{\sigma_1,\sigma_2=\pm} \Bigg[\cR_4(\sigma_i,\mathbf{x}_i)\left(P_{-\sigma_1}\cdot S(\mathbf{x}_1,\mathbf{x}_2)\cdot P_{\sigma_1}\right)_{\beta}^{~\,\,\,\alpha}\left(P_{-\sigma_2}\cdot S(\mathbf{x}_3,\mathbf{x}_4)\cdot P_{\sigma_2}\right)_{\delta}^{~\,\,\,\gamma}-\left(\mathbf{x}_2\leftrightarrow\mathbf{x}_4,\,\beta\leftrightarrow\delta\right)\Bigg]~,
\end{align}
with 
\begin{multline}
\cR_4(\sigma_i,\mathbf{x}_i)\equiv\left\langle e^{i \lambda_{\rm T}^{\frac{1}{2}}\left(\alpha(\mathbf{x}_1)-\alpha(\mathbf{x}_2) \right)+i \lambda_{\rm T}^{\frac{1}{2}}\left(\alpha(\mathbf{x}_3)-\alpha(\mathbf{x}_4) \right)+\sigma_1\lambda_{\rm T}^{\frac{1}{2}}\left(\varphi(\mathbf{x}_1)-\varphi(\mathbf{x}_2)\right)+\sigma_2\lambda_{\rm T}^{\frac{1}{2}}\left(\varphi(\mathbf{x}_3)-\varphi(\mathbf{x}_4)\right)}\right\rangle_{\rm reg.}\\ -\left\langle e^{i \lambda_{\rm T}^{\frac{1}{2}}\left(\alpha(\mathbf{x}_1)-\alpha(\mathbf{x}_2) \right)+\sigma_1\lambda_{\rm T}^{\frac{1}{2}}\left(\varphi(\mathbf{x}_1)-\varphi(\mathbf{x}_2)\right)}\right\rangle_{\rm reg.}\left\langle e^{i \lambda_{\rm T}^{\frac{1}{2}}\left(\alpha(\mathbf{x}_3)-\alpha(\mathbf{x}_4) \right)+\sigma_2\lambda_{\rm T}^{\frac{1}{2}}\left(\varphi(\mathbf{x}_3)-\varphi(\mathbf{x}_4)\right)}\right\rangle_{\rm reg.}~.
\end{multline}
After some simple manipulations, we find 
\begin{align}
\cR_4(\sigma_i,\mathbf{x}_i)&=\cR_2(\mathbf{x}_1,\mathbf{x}_2)\cR_2(\mathbf{x}_3,\mathbf{x}_4)\left\lbrace e^{\lambda_{\rm T}\left[\left(G^\alpha_{14}-G^\alpha_{24}-G^\alpha_{13}+G^\alpha_{23}\right)-\sigma_1\sigma_2\left(G^\varphi_{14}-G^\varphi_{24}-G^\varphi_{13}+G^\varphi_{23}\right)\right]}-1\right\rbrace~,\nonumber\\
&=\left(\frac{2 e^{-1}}{u_{12}^E}\right)^{\frac{w^2}{4(1+w)}}\left(\frac{2 e^{-1}}{u_{34}^E}\right)^{\frac{w^2}{4(1+w)}}\left[\left(\frac{u_{14}^E\,u_{23}^E}{u_{13}^E u_{24}^E}\right)^{-\frac{w}{4(1+w)}\left(1-\sigma_1\sigma_2+w\right)}-1\right]~,
\end{align}
where recall that $w=\frac{\lambda_{\rm T}}{\pi}$~. If we write the define the cross ratio $x$ (and its complex conjugate $\bar x$) via the following relations: 
\begin{equation}
   \frac{u_{14}^E\,u_{23}^E}{u_{13}^E u_{24}^E}\equiv x\bar x~,\qquad \qquad  \frac{u_{12}^E\,u_{34}^E}{u_{13}^E u_{24}^E}\equiv (1-x)(1-\bar x)~,
\end{equation}
then we can write the non-zero components of the four-point function (in the complex coordinates of \eqref{eq:diracstereo3}) below:
\begin{align}
   \frac{ \left\langle \bar\chi^{1}(\mathbf{x}_1)\chi_{2}(\mathbf{x}_2)\bar\chi^1(\mathbf{x}_3)\chi_2(\mathbf{x}_4)\right\rangle_c}{\left\langle \bar\chi^{1}(\mathbf{x}_1)\chi_{2}(\mathbf{x}_2)\right\rangle\left\langle\bar\chi^1(\mathbf{x}_3)\chi_2(\mathbf{x}_4)\right\rangle}=& -(x \bar x)^{-\frac{w^2}{4(1+w)}}\left\lbrace\left[(x \bar x)^{\frac{w^2}{4(1+w)}}-1\right]\right.\nonumber\\&\qquad\qquad\qquad\qquad\left.+\frac{1-\bar x}{\bar x}\left[\left((1-x)(1-\bar x)\right)^{\frac{w^2}{4(1+w)}}-1\right]\right\rbrace~,\nonumber\\
      \frac{ \left\langle \bar\chi^{2}(\mathbf{x}_1)\chi_{1}(\mathbf{x}_2)\bar\chi^2(\mathbf{x}_3)\chi_1(\mathbf{x}_4)\right\rangle_c}{\left\langle \bar\chi^{2}(\mathbf{x}_1)\chi_{1}(\mathbf{x}_2)\right\rangle\left\langle\bar\chi^2(\mathbf{x}_3)\chi_1(\mathbf{x}_4)\right\rangle}=& -(x \bar x)^{-\frac{w^2}{4(1+w)}}\left\lbrace\left[(x \bar x)^{\frac{w^2}{4(1+w)}}-1\right]\right.\nonumber\\&\qquad\qquad\qquad\qquad\left.+\frac{1- x}{ x}\left[\left((1-x)(1-\bar x)\right)^{\frac{w^2}{4(1+w)}}-1\right]\right\rbrace~,\nonumber\\
      \frac{\left\langle \bar\chi^{1}(\mathbf{x}_1)\chi_{2}(\mathbf{x}_2)\bar\chi^2(\mathbf{x}_3)\chi_1(\mathbf{x}_4)\right\rangle_c}{\left\langle \bar\chi^{1}(\mathbf{x}_1)\chi_{2}(\mathbf{x}_2)\right\rangle\left\langle\bar\chi^2(\mathbf{x}_3)\chi_1(\mathbf{x}_4)\right\rangle}=&\frac{\left\langle \bar\chi^{2}(\mathbf{x}_1)\chi_{1}(\mathbf{x}_2)\bar\chi^1(\mathbf{x}_3)\chi_2(\mathbf{x}_4)\right\rangle_c}{\left\langle \bar\chi^{2}(\mathbf{x}_1)\chi_{1}(\mathbf{x}_2)\right\rangle\left\langle\bar\chi^1(\mathbf{x}_3)\chi_2(\mathbf{x}_4)\right\rangle}= (x \bar x)^{-\frac{w(2+w)}{4(1+w)}}-1~,\label{eq:4ptThirring}
\end{align}
If we add back in the disconnected parts, then we have instead: 
\begin{align}
   \frac{ \left\langle \bar\chi^{1}(\mathbf{x}_1)\chi_{2}(\mathbf{x}_2)\bar\chi^1(\mathbf{x}_3)\chi_2(\mathbf{x}_4)\right\rangle}{\left\langle \bar\chi^{1}(\mathbf{x}_1)\chi_{2}(\mathbf{x}_2)\right\rangle\left\langle\bar\chi^1(\mathbf{x}_3)\chi_2(\mathbf{x}_4)\right\rangle}=& \frac{1}{\bar{x}}(x \bar x)^{-\frac{w^2}{4(1+w)}}~,\nonumber\\
   \frac{ \left\langle \bar\chi^{2}(\mathbf{x}_1)\chi_{1}(\mathbf{x}_2)\bar\chi^2(\mathbf{x}_3)\chi_1(\mathbf{x}_4)\right\rangle}{\left\langle \bar\chi^{2}(\mathbf{x}_1)\chi_{1}(\mathbf{x}_2)\right\rangle\left\langle\bar\chi^2(\mathbf{x}_3)\chi_1(\mathbf{x}_4)\right\rangle}=& \frac{1}{x}(x \bar x)^{-\frac{w^2}{4(1+w)}}~,\nonumber\\
     \frac{\left\langle \bar\chi^{1}(\mathbf{x}_1)\chi_{2}(\mathbf{x}_2)\bar\chi^2(\mathbf{x}_3)\chi_1(\mathbf{x}_4)\right\rangle}{\left\langle \bar\chi^{1}(\mathbf{x}_1)\chi_{2}(\mathbf{x}_2)\right\rangle\left\langle\bar\chi^2(\mathbf{x}_3)\chi_1(\mathbf{x}_4)\right\rangle}=&\frac{\left\langle \bar\chi^{2}(\mathbf{x}_1)\chi_{1}(\mathbf{x}_2)\bar\chi^1(\mathbf{x}_3)\chi_2(\mathbf{x}_4)\right\rangle}{\left\langle \bar\chi^{2}(\mathbf{x}_1)\chi_{1}(\mathbf{x}_2)\right\rangle\left\langle\bar\chi^1(\mathbf{x}_3)\chi_2(\mathbf{x}_4)\right\rangle}= (x \bar x)^{-\frac{w(2+w)}{4(1+w)}}~.
\end{align}

%%%%%%%%%%%%%%%%%%%%%%%%%%%%%%%%%%%%%%%%%%%%%%%%%%%%%%%%%%%%%%%%%
\subsection{The \texorpdfstring{$\eta$-$\Psi$}{eta psi} model}
\label{app:SchThirgenfunc}
%%%%%%%%%%%%%%%%%%%%%%%%%%%%%%%%%%%%%%%%%%%%%%%%%%%%%%%%%%%%%%%%%
In this section we will derive the full generating functional of $\eta$ correlators \eqref{eq:generating functional}. Some parts of this derivation are easier than when we computed the Thirring generating functional, but in certain parts, things get a bit more complicated. We remind the reader that we are interested in computing c.f. \eqref{eq:generating functional} and \eqref{eq:boseaction}
\begin{equation}
    e^{W\left[\bar{\theta},\theta \right]} = \int \frac{D \bar{\eta} D{\eta} D B D A}{\tn{vol }\cG} e^{-S_{\rm b}}  e^{\int_{S^2}\dd^2 x \sqrt{g}\left({\bar{\theta}}\eta + \bar{\eta}{\theta}\right)} \, .
\end{equation}
with
\begin{equation}
    S_{\rm b} = \int_{S^2} \textnormal{d}^2 x \sqrt{g} \left[\frac{1}{8\pi} \partial_\mu B \partial^\mu B + \frac{1}{4q^2} F_{\mu \nu}F^{\mu \nu}  - \frac{i }{4\pi} B \epsilon^{\mu \nu} F_{\mu \nu} +\bar{\eta}\, \gamma^\mu \left( \nabla_\mu - \frac{\g}{2} \epsilon_{\mu \nu} \partial^\nu B\right)\eta\right]~.
\end{equation}
We start with the fermions. Let us define:  
\begin{equation}
    Z_\eta\equiv \int {D \bar{\eta} D{\eta} } e^{-\int_{S^2}\dd^2 x \sqrt{g}\left[\bar{\eta}\, \gamma^\mu \left( \nabla_\mu+i \cA_\mu\right)\eta-\left({\bar{\theta}}\eta + \bar{\eta}{\theta}\right)\right]}  \, ,
\end{equation}
where we have inserted a placeholder gauge field: $\cA_\mu\equiv i \frac{\g}{2} \epsilon_{\mu \nu} \partial^\nu B$. We need to compute $Z_\eta$ on our way to obtaining the full generating functional. As we saw in \eqref{Thirring:FermRot} and \eqref{eq:thirringactionshift}, performing the following \emph{local} axial rotation of the fermions: 
\begin{equation}
    \eta(\mathbf{x}) \rightarrow e^{i\beta(\mathbf{x})\gamma_*}  \eta(\mathbf{x}) \, , \qquad \bar{\eta}(\mathbf{x}) \rightarrow \bar{\eta}(\mathbf{x})e^{i \beta(\mathbf{x})\gamma_*} \, ,
    \label{SchwThirring:FermRot}
\end{equation}
results in the following shift of the action (not including sources) 
\begin{equation}
    S\rightarrow S-\int_{S^2}\dd^2x\sqrt{g}\,\left[\bar{\eta}\gamma^\mu\eta\right]\epsilon_{\mu\nu}\partial^\nu\beta~.
\end{equation}
along with the compensating anomalous transformation of the measure \citep{Roskies:1980jh}: 
\begin{equation}
    D \bar{\eta}D\eta \rightarrow D \bar{\eta}D\eta \exp\left[ + \frac{i}{2\pi}\int\dd^2 x \sqrt{g} \left(\beta(\mathbf{x})\epsilon^{\mu \nu}\cF_{\mu \nu} - i \beta(\mathbf{x})\nabla^2 \beta(\mathbf{x}) \right)\right] \, ,
\end{equation}
where $\cF_{\mu\nu}\equiv\partial_\mu\cA_\nu-\partial_\nu\cA_\mu$ is the field strength associated with the background field $\cA_\mu=i \frac{\g}{2} \epsilon_{\mu \nu} \partial^\nu B$.
Putting everything together, under this local rotation, we find that 
\begin{equation}
    Z_\eta= \int {D \bar{\eta} D{\eta} } e^{-\int_{S^2}\dd^2 x \sqrt{g}\left[\bar{\eta}\, \gamma^\mu \left( \nabla_\mu-\epsilon_{\mu\nu}\partial^\nu\left(\frac{\g}{2}B+\beta\right)\right)\eta-\frac{i}{2\pi}\left(\beta(\mathbf{x})\epsilon^{\mu \nu}\cF_{\mu \nu} - i \beta(\mathbf{x})\nabla^2 \beta(\mathbf{x}) \right)-\left({\bar{\theta}}e^{i\beta\gamma_*}\eta + \bar{\eta}e^{i\beta\gamma_*}{\theta}\right)\right]}  \, ,
\end{equation}
the advantage of which is immediately clear. If we choose $\beta=-\frac{\g}{2}B$, the coupling between $\eta$ and $B$ disappears from the action and we are left with: 
\begin{equation}
    Z_\eta= \int {D \bar{\eta} D{\eta} } e^{-\int_{S^2}\dd^2 x \sqrt{g}\left[\bar{\eta}\slashed\nabla\eta-\frac{\g^2}{8\pi}B(-\nabla^2)B-\left({\bar{\theta}}e^{-i\frac{\g}{2}B\gamma_*}\eta + \bar{\eta}e^{-i\frac{\g}{2}B\gamma_*}{\theta}\right)\right]}  \, .
\end{equation}
Decoupling $\eta$ and $B$ in the action comes at the expense of introducing a vertex operator of $B$ in the sources as we saw in the Thirring model. We will deal with this in due course. 

We are now free to integrate out the fermions $\eta$ and $\bar\eta$ leaving: 
\begin{equation}
    Z_\eta= \det\left(\slashed{\nabla}\right) e^{\int_{S^2}\dd^2 x \sqrt{g}\frac{\g^2}{8\pi}B(-\nabla^2)B+\int_{S^2}\dd^2 x\,\dd^2 y \sqrt{g_x}\sqrt{g_y}{\bar{\theta}}(\mathbf{x})\cT(\mathbf{x},\mathbf{y}){\theta}(\mathbf{y})}
\end{equation}
where we have defined the dressed propagator: 
\begin{equation}
     \cT(\mathbf{x},\mathbf{y})\equiv e^{-i\frac{\g}{2}B(\mathbf{x})\gamma_*}S(\mathbf{x},\mathbf{y})e^{-i\frac{\g}{2}B(\mathbf{y})\gamma_*}~, 
\end{equation}
and where $S(\mathbf{x},\mathbf{y})$ is the standard Green's function for the Dirac operator on the $S^2$.
Using the identity \eqref{eq:fermicorridentity} derived in the previous section, we then may write
\begin{equation}
    \cT(\mathbf{x},\mathbf{y})= \sum_{\sigma=\pm} e^{i\sigma\frac{\g}{2}\left(B(\mathbf{x})-B(\mathbf{y})\right)}P_{-\sigma}\cdot S(\mathbf{x},\mathbf{y})\cdot P_{\sigma}~.
\end{equation}
Our next task is to integrate out the gauge field. Plugging in the above result for $Z_\eta$ into our definition of the generating functional, we have: 
\begin{equation}
    e^{W\left[\bar{\theta},\theta \right]} = \det\left(\slashed{\nabla}\right)\int \frac{ D B D A}{\tn{vol }\cG} e^{-S_{\rm b}^{\rm red.}[B,A] +\int_{S^2}\dd^2 x\,\dd^2 y \sqrt{g_x}\sqrt{g_y}{\bar{\theta}}(\mathbf{x})\cT_{\rm ST}(\mathbf{x},\mathbf{y}){\theta}(\mathbf{y})} \, 
\end{equation}
where we have introduce the reduced action:
\begin{equation}
    S_{\rm b}^{\rm red.}[B,A]\equiv \int_{S^2} \textnormal{d}^2 x \sqrt{g} \left[\frac{1-\g^2}{8\pi} \partial_\mu B \partial^\mu B + \frac{1}{4q^2} F_{\mu \nu}F^{\mu \nu}  - \frac{i }{4\pi} B \epsilon^{\mu \nu} F_{\mu \nu} \right]~,
\end{equation}
and the shift in $B$'s kinetic term is due to the anomaly. Note that we need to take $-1<\g<1$ in order for fluctuations of $B$ to be Gaussian suppressed.
We will parametrize the space of gauge field configurations using a Hodge decomposition: 
\begin{equation}
    A_\mu^{(k)}(\mathbf{x})=k C_\mu(\mathbf{x}) +\epsilon_{\mu\nu}\partial^\nu \Phi(\mathbf{x})+i h^{-1}(\mathbf{x})\partial_\mu h(\mathbf{x})~.\label{eq:gaugefieldparam}
\end{equation}
It is known that on the $S^2$, the space of gauge-field configurations splits up into instanton sectors, so here $k\in \mathbb{Z}$ labels the sector and $C_\mu$ is a monopole background of unit charge. So far we have been agnostic on our choice of coordinates, but, e.g. in spherical coordinates, we would have: 
\begin{equation}
    C_\mu \dd \mathbf{x}^\mu=-\frac{1}{2}(1-\cos\theta)\dd\phi~.
\end{equation}
The function $\Phi(\mathbf{x})$ represents the transverse gauge configurations in Lorentz gauge. It has no zero-mode. Finally, $h=e^{i\alpha(\mathbf{x})}\in U(1)$ represents the longitudinal fluctuations of the gauge field. The field strength in the parametrization \eqref{eq:gaugefieldparam} takes the form: 
\begin{equation}
    F_{\mu\nu}^{(k)}=-\epsilon_{\mu\nu}\left(\frac{k}{2\ell^2}+\nabla^2\Phi\right)~.
\end{equation}
Since $B$ is a compact scalar, its zero-mode needs to be treated separately. We will follow \citep{Aguilera-Damia:2026dbk}. Let us define the zero-mode $b\in[0,2\pi)$ and the field parametrizations orthogonal to $b$ as follows: 
\begin{equation}
b\equiv \frac{1}{4\pi\ell^2} \int_{S^2} \dd^2 x \sqrt{g}\,   B(\mathbf{x})~,\qquad\qquad B'(\mathbf{x})\equiv B(\mathbf{x})-b~,\label{eq:Bprimedef}
\end{equation}
then the reduced action in each instanton sector reduces to: 
\begin{equation}
    S_E^{(k){\rm red.}} = \frac{\pi k^2}{2 q^2 \ell^2} + i\, k\,b + \int_{S^2} \dd^2 x \sqrt{g} \left[ \frac{1-\g^2}{8\pi} \partial_\mu B'\,\partial^\mu B' +\frac{1}{2q^2} \left( \nabla^2 \Phi\right)^2 + \frac{i }{2\pi } B'\,\nabla^2 \Phi  \right] \, ,
\end{equation}
after droping total derivatives. We observe that the zero-mode $b$ couples to the instanton number, but otherwise does not participate in the dynamics. For the purposes of integrating out $\Phi$, it will be useful to write this as: 
\begin{equation}
    S_E^{(k){\rm red.}} = \frac{\pi k^2}{2 q^2 \ell^2} + i k\,b + \int_{S^2} \dd^2 x \sqrt{g} \left[ \frac{1-\g^2}{8\pi}  B'\left(-\nabla^2+\frac{q^2}{\pi\left(1-\g^2\right)}\right) B' +\frac{1}{2q^2} \left(\nabla^2 \Phi+\frac{i  q^2}{2\pi} B'\right)^2  \right] \, .\label{eq:completesqure}
\end{equation} 
and note that
\begin{equation}
    \cT_{\rm ST}(\mathbf{x},\mathbf{y})= \sum_{\sigma=\pm} e^{i\sigma\frac{\g}{2}\left(B'(\mathbf{x})-B'(\mathbf{y})\right)}P_{-\sigma}\cdot S(\mathbf{x},\mathbf{y})\cdot P_{\sigma}~.
\end{equation}
does not depend on the zero-mode $b$. Putting everything together: 
\begin{multline}
    e^{W\left[\bar{\theta},\theta \right]} =\det\left(\slashed{\nabla}\right)\sum_{k=-\infty}^\infty e^{-\frac{\pi k^2}{2q^2 \ell^2} } \frac{\ell}{\ell_{\rm UV}}\int_0^{2\pi}\dd b\, e^{-i\,k\,b}\int \frac{ D B' D \Phi Dh}{\tn{vol }\cG}J_{\Phi,h}\\\times e^{-\int_{S^2} \dd^2 x \sqrt{g} \left[ \frac{1-\g^2}{8\pi}  B'\left(-\nabla^2+\frac{q^2}{\pi\left(1-v^2\right)}\right) B' +\frac{1}{2q^2} \left(\nabla^2 \Phi+\frac{i  q^2}{2\pi} B'\right)^2  \right] +\int_{S^2}\dd^2 x\,\dd^2 y \sqrt{g_x}\sqrt{g_y}{\bar{\theta}}(\mathbf{x})\cT(\mathbf{x},\mathbf{y}){\theta}(\mathbf{y})} \, ~.
\end{multline}
There are a few things to note about the above expression. Firstly the integration measure for $b$ includes an ultraviolet length scale $\ell_{\rm UV}\equiv 1/\Lambda_{\rm UV}$ as well as our infrared length scale $\ell$~. For this we refer the reader to the appendix of \citep{Aguilera-Damia:2026dbk} for details. Furthermore the remainder of the integration measure includes the Jacobian determinant that results from parametrizing the gauge field as in \eqref{eq:gaugefieldparam}. This Jacobian is given by
\begin{equation}\label{jac}
J_{\Phi,h} = {\left|{\det}'\, \partial_\mu | \times | {\det}'\, \epsilon_{\mu\nu} \partial^\nu \right|} \equiv {\det}' \left(-\nabla^2\right)~,
\end{equation}
where $\det'$ denotes a functional integral with the zero-mode removed. Moreover, note that the integral over $b$ collapses the instanton sum to the $k=0$ sector and that the integral over $h$ cancels essentially entirely with $\textnormal{vol } \cG$. Again, following \citep{Aguilera-Damia:2026dbk}, we quote: 
\begin{equation}\label{eq: Dh int}
\int \frac{ Dh}{\textnormal{vol}\,\mathcal{G}}= \frac{\ell_{\rm UV}}{2\pi\ell}~.
\end{equation}
 Finally, the integral over $\Phi$ results in a factor of $\left(\det'\left[\frac{1}{q^2}\left(-\nabla^2\right)^2\right]\right)^{-1/2}$. Putting everything together, we have: 
\begin{multline}
    e^{W_{\rm ST}\left[\bar{\theta},\theta \right]} =\frac{\det\left(\slashed{\nabla}\right){\det}' \left(-\nabla^2\right)}{2\pi\left(\det'\left[\frac{1}{q^2}\left(-\nabla^2\right)^2\right]\right)^{1/2}} \\\times\int D B'  e^{-\int_{S^2} \dd^2 x \sqrt{g} \left[ \frac{1-\g^2}{8\pi}  B'\left(-\nabla^2+\frac{q^2}{\pi\left(1-\g^2\right)}\right) B'  \right] +\int_{S^2}\dd^2 x\,\dd^2 y \sqrt{g_x}\sqrt{g_y}{\bar{\theta}}(\mathbf{x})\cT(\mathbf{x},\mathbf{y}){\theta}(\mathbf{y})} \, ~.
\end{multline}
Note however, that the ratio of determinants in the first line will cancel in any computation of a correlation function, so we will henceforth drop this prefactor. Putting everything together, we have: 
\begin{equation}
    e^{W\left[\bar{\theta},\theta \right]} =\int D B'  e^{-\int_{S^2} \dd^2 x \sqrt{g} \left[ \frac{1-\g^2}{8\pi}  B'\left(-\nabla^2+\frac{q^2}{\pi\left(1-\g^2\right)}\right) B'  \right] +\int_{S^2}\dd^2 x\,\dd^2 y \sqrt{g_x}\sqrt{g_y}{\bar{\theta}}(\mathbf{x})\cT(\mathbf{x},\mathbf{y}){\theta}(\mathbf{y})} \, ~,
\end{equation}
with 
\begin{equation}
    \boxed{\cT(\mathbf{x},\mathbf{y})= \sum_{\sigma=\pm} e^{i\sigma\frac{\g}{2}\left(B'(\mathbf{x})-B'(\mathbf{y})\right)}P_{-\sigma}\cdot S(\mathbf{x},\mathbf{y})\cdot P_{\sigma}}~.
\end{equation}
and we remind the reader that $B'$ is a field devoid of a zero-mode, and hence is not locally defined. 

It is worth highlighting the differences between the above generating functional and the Thirring one \eqref{eq:thirringnodets}. Here we have only one \emph{massive} field $B'$ to integrate over, whereas in the Thirring case, we must still integrate over \emph{two} massless fields. Using these generating functionals, we will compare and contrast the various correlation functions between these theories. 

%%%%%%%%%%%%%%%%%%%%%%%%%%%%%%%%%%%%%%%%%%%%%%%%%%%%%%%%%%%%%%%%%
\subsection{The \texorpdfstring{$\eta$-$\Psi$}{eta psi} model with a Thirring interaction}\label{ap:addedthirringint}
%%%%%%%%%%%%%%%%%%%%%%%%%%%%%%%%%%%%%%%%%%%%%%%%%%%%%%%%%%%%%%%%%
In this section we deform the Schwinger-Thirring theory \eqref{eq:fermaction} by the addition of a pure Thirring interaction \eqref{def:PureThirring} for the neutral fermion $\eta(\mathbf{x})$. Explicitly, the bosonised action is given by 
\begin{multline}
    S_{\rm def} = \int_{S^2} \textnormal{d}^2 x \sqrt{g} \left[\frac{1}{8\pi} \partial_\mu B \partial^\mu B + \frac{1}{4q^2} F_{\mu \nu}F^{\mu \nu}  - \frac{i }{4\pi} B \epsilon^{\mu \nu} F_{\mu \nu} \right.\\\left.+\bar{\eta}\, \gamma^\mu \left( \nabla_\mu - \frac{\g}{2} \epsilon_{\mu \nu} \partial^\nu B\right)\eta + \frac{\lambda_{\tn{T}}}{2}\left(\bar{\eta}\gamma^\mu \eta \right)^2\right]~,
\end{multline}
where we remind the reader that $\g=\frac{\lambda}{2\pi}$.
The derivation of the generating functional will mimic the details found in the previous appendices, so then we keep the presentation minimal. We are interested in computing 
\begin{equation}
    e^{W_{\tn{def}}\left[\bar{\theta},\theta \right]} = \int \frac{D\bar{\eta}D\eta DB DA}{\tn{vol }\cG} e^{-S_{\tn{def}}} e^{\int_{S^2}\dd^2 x \sqrt{g} \left(\bar{\theta}\eta + \bar{\eta}\theta \right)} \, .
\end{equation}
The steps are as follows: first perform a Hubbard-Stratonovich transformation on the Thirring coupling by introducing a vector field $\cB_\mu$ as in \eqref{Thirring:HS1stAction} which we parametrize as in \eqref{eq:ThirringBParam}. Secondly, we follow this by a chiral rotation of the neutral fermion 
\begin{equation}
    \eta(\mathbf{x}) \to e^{i \lambda_{T}^\frac12\alpha(\mathbf{x}) + i \beta(\mathbf{x}) \gamma_*} \eta(\mathbf{x}) \, , \qquad \bar{\eta}(\mathbf{x}) \rightarrow \bar{\eta}(\mathbf{x}) e^{-i \lambda_{\tn{T}}^\frac12 \alpha(\mathbf{x}) + i \beta(\mathbf{x}) \gamma_*} \, ,
\end{equation}
and we choose the rotation parameter to cancel the interaction between the different fields 
\begin{equation}
    \beta(\mathbf{x}) = i \lambda_{\tn{T}}^\frac12 \varphi(\mathbf{x}) - \frac{v}{2} B(\mathbf{x}) \, .
\end{equation}
This chiral rotation does not come for free, as we obtain new terms in our effective action stemming from the anomaly \eqref{eq:anomaly}.
Third, we integrate out the gauge field and the zero-mode of $B$ and are left with:
\begin{multline}
    S_{\tn{def}} =\frac{1}{2}\int \dd^2 x \sqrt{g} \left[\frac{1-\g^2}{4\pi} B'\left(-\nabla^2 + \frac{q^2}{\pi\left(1-\g^2\right)} \right)B' + \frac{i \g \lambda_{\tn{T}}^\frac12}{\pi} \varphi\left(-\nabla^2 \right)B \right. \\ 
    \left. + \left(1+\frac{\lambda_{\tn{T}}}{\pi} \right)\varphi\left(-\nabla^2 \right)\varphi + \alpha\left(-\nabla^2 \right)\alpha\right] \, .
\end{multline}
We are almost done, we simply need to get rid of the cross term. To this end we shift 
\begin{equation}
      \varphi(\mathbf{x}) \to \varphi(\mathbf{x}) - \frac{i \g \lambda_{\tn{T}}^\frac12}{2\pi\left(1+\frac{\lambda_{\rm T}}{\pi}\right)} B'(\mathbf{x}) \, ,
\end{equation}
and finally we have 
\begin{multline}
    S_{\tn{def}} =\frac{1}{2}\int \dd^2 x \sqrt{g} \left[\frac{1-\g^2+w}{4\pi(1+w)} B'\left(-\nabla^2 + \frac{q^2(1+w)}{\pi\left(1-\g^2+w\right)} \right)B'  \right. \\ 
    \left. + \left(1+w \right)\varphi\left(-\nabla^2 \right)\varphi + \alpha\left(-\nabla^2 \right)\alpha\right] \, .
\end{multline}
with $w=\frac{\lambda_{\rm T}}{\pi}$ as before.
We also introduce 
\begin{equation}
    \boxed{\cT_{\tn{def}}(\mathbf{x},\mathbf{y}) = e^{i \lambda_{\rm T}^{\frac{1}{2}}\left( \alpha(\mathbf{x})-\alpha(\mathbf{y})\right)} \sum_{\sigma=\pm} e^{\sigma \left[\lambda_{\rm T}^{\frac{1}{2}}\left(\varphi(\mathbf{x})-\varphi(\mathbf{y}) \right) + i\frac{v}{2(1+w)}\left(B'(\mathbf{x})-B'(\mathbf{y}) \right) \right]} P_{-\sigma}\cdot S(\mathbf{x},\mathbf{y})\cdot P_\sigma}
\end{equation}
which arises from the various field rotations as applied to the source term. We finally have 
\begin{equation}
    e^{W_{\tn{def}}\left[\bar{\theta},\theta \right]} = \int DB' D\varphi D\alpha \, e^{-S_{\tn{def}}} e^{\int_{S^2} \dd^2 x \dd^2 y \sqrt{g}\sqrt{g} \, \bar{\theta}(\mathbf{x}) \cT_{\tn{def}}(\mathbf{x},\mathbf{y}) \theta(\mathbf{y})} \, ,
\end{equation}
where none of the fields to be path-integrated over include a zero-mode.
The Green's functions of the scalars $\varphi(\mathbf{x}),\alpha(\mathbf{x})$ can be read off from \eqref{Thirring:GreensFunctions}, while for the compact field $B'(\mathbf{x})$ we now have 
\begin{equation}
    \Delta_{v,w}\left(\Delta_{v,w}-1 \right) = - \frac{q^2  \ell^2(1+w)}{\pi\left(1-\g^2+w \right)} \, ,
\end{equation}
and 
\begin{equation}
G_{B'}^{\Delta_{v,w}}(\mathbf{x},\mathbf{y})=\frac{4\pi(1+w)}{1-\g^2+w}\left[ \cG^{\Delta_{v,w}}(\mathbf{x},\mathbf{y}) +\frac{1}{4\pi\Delta_{v,w}(\Delta_{v,w}-1)}\right]~.\label{STdeformation:Bprimepropagator2}
\end{equation}
We have chosen to label things such that $\Delta_{v,w=0}=\Delta_v$ matching \eqref{eq:deltadef}.

%%%%%%%%%%%%%%%%%%%%%%%%%%%%%%%%%%%%%%%%%%%%%%%%%%%%%%%%%%%%%%%%%
\subsubsection{\texorpdfstring{$\eta$-$\Psi$}{eta psi}-Thirring two-point function}
%%%%%%%%%%%%%%%%%%%%%%%%%%%%%%%%%%%%%%%%%%%%%%%%%%%%%%%%%%%%%%%%%
We now proceed to compute the two-point function of the neutral fermion in the presence of the three-coupling constants $(q,\lambda_{\rm ST}, \lambda_{\rm T})$, namely 
\begin{equation}
\begin{split}
    \braket{\bar{\eta}(\mathbf{x})^\alpha\eta(\mathbf{y})_\beta}_c &= - \left.\frac{\delta^2 W_{\tn{def}}\left[\bar{\theta},\theta \right]}{\delta \theta_\alpha(\mathbf{x}) \delta \bar{\theta}^\beta(\mathbf{y})} \right\rvert_{\bar\theta,\theta=0} \\ 
    &= \sum_{\sigma=\pm}\cR_2(\mathbf{x},\mathbf{y}) \cQ_2(\mathbf{x},\mathbf{y})P_{-\sigma}\cdot S(\mathbf{x},\mathbf{y})\cdot P_\sigma \, ,
\end{split}
\end{equation}
where as before we define 
\begin{equation}
\begin{split}
    \cR_2(\mathbf{x},\mathbf{y}) &= \left\langle e^{i \lambda_{\rm T}^{\frac{1}{2}}\left( \alpha(\mathbf{x})-\alpha(\mathbf{y})\right)}  e^{\sigma \lambda_{\rm T}^{\frac{1}{2}}\left(\varphi(\mathbf{x})-\varphi(\mathbf{y}) \right) }\right\rangle _{\tn{reg}} \, , \\ 
    \cQ_2^w(\mathbf{x},\mathbf{y}) &= \left\langle   e^{  i\sigma\frac{v}{2(1+w)}\left(B'(\mathbf{x})-B'(\mathbf{y}) \right)}\right\rangle _{\tn{reg}} \, ,
\end{split}
\end{equation}
where we have exploited the fact that the path integrals over the different fields effectively decouple. 
Performing the corresponding integral we readily find $\cR_2$ is as in \eqref{eq:r2exp}
\begin{equation}
\cR_2(\mathbf{x},\mathbf{y}) = e^{\lambda_{\rm T}\left( G_\alpha(\mathbf{x},\mathbf{y})-G_\varphi(\mathbf{x},\mathbf{y})\right)} = \left( \frac{2 e^{-1}}{u^E_{\mathbf{xy}}} \right)^{\frac{w^2}{4(1+w)}} \, ,
\end{equation}
and 
\begin{equation}
    \cQ_2^w(\mathbf{x},\mathbf{y})  = e^{\frac{\g^2}{4(1+w)\left(1-\g^2+w \right)}\left(\psi\left( \Delta_{v,w}\right)+\psi\left(1-\Delta_{v,w} \right) + 2\gamma_E-1 \right)} e^{\frac{\pi \g^2}{(1+w)\left(1 - \g^2+w \right)}\cG^{\Delta_{v,w}}(\mathbf{x},\mathbf{y})} \, ,
\end{equation}
yielding 
\begin{equation}
    \left\langle\bar{\eta}(\mathbf{x})^\alpha\eta(\mathbf{y})_\beta\right\rangle_c =   \cR_2(\mathbf{x},\mathbf{y}) \cQ_2^w(\mathbf{x},\mathbf{y})\,S(\mathbf{x},\mathbf{y})_{\beta}^{~\,\,\,\alpha}  \, .
\end{equation}
Note that $\cQ_2^{w=0}=\cQ_2$ matching \eqref{eq:Qdef}.

%%%%%%%%%%%%%%%%%%%%%%%%%%%%%%%%%%%%%%%%%%%%%%%%%%%%%%%%%%%%%%%%%
\subsubsection{\texorpdfstring{$\eta$-$\Psi$}{eta psi}-Thirring four point functions}
%%%%%%%%%%%%%%%%%%%%%%%%%%%%%%%%%%%%%%%%%%%%%%%%%%%%%%%%%%%%%%%%%
Proceeding to the next non-trivial correlation function we compute 
\begin{align}
   & \left\langle\bar{\eta}^\alpha(\mathbf{x}_1) \eta_\beta(\mathbf{x}_2) \bar{\eta}^\gamma(\mathbf{x}_3)\eta_\delta(\mathbf{x}_4)\right\rangle_c = \left. \frac{\delta W_{\tn{def}}\left[ \bar{\theta},\theta \right]}{\delta \theta_\alpha(\mathbf{x}_1) \delta\bar{\theta}^\beta(\mathbf{x}_2)\delta\theta_\gamma(\mathbf{x}_3)\delta\bar{\theta}^\delta(\mathbf{x}_4)} \right\lvert_{\theta,\bar{\theta}=0} \, \nonumber\\
   &=\sum_{\sigma_1,\sigma_2=\pm} \Bigg[\cC_4(\sigma_i,\mathbf{x}_i)\left(P_{-\sigma_1}\cdot S(\mathbf{x}_1,\mathbf{x}_2)\cdot P_{\sigma_1}\right)_{\beta}^{~\,\,\,\alpha}\left(P_{-\sigma_2}\cdot S(\mathbf{x}_3,\mathbf{x}_4)\cdot P_{\sigma_2}\right)_{\delta}^{~\,\,\,\gamma}-\left(\mathbf{x}_2\leftrightarrow\mathbf{x}_4,\,\beta\leftrightarrow\delta\right)\Bigg]~.
\end{align}

In terms of the cross ratio \eqref{crossratio} and the $w$-deformed cross ratio generalizing \eqref{eq:stronglycoupledcrossratio}
\begin{equation}
    e^{-4\pi\left(\cG^{\Delta_{v,w}}_{14}-\cG^{\Delta_{v,w}}_{24}-\cG^{\Delta_{v,w}}_{13}+\cG^{\Delta_{v,w}}_{23}\right)}\equiv Y\bar Y~,\quad\quad e^{-4\pi\left(\cG^{\Delta_{v,w}}_{12}-\cG^{\Delta_{v,w}}_{24}-\cG^{\Delta_{v,w}}_{13}+\cG^{\Delta_{v,w}}_{34}\right)}\equiv\left(1-Y\right)\left(1-\bar Y\right)~.\label{eq:stronglycoupledcrossratio2}
\end{equation}
These coefficients appearing above can be written as 
\begin{multline}
    \cC_4(\sigma_i,\mathbf{x}_i) = \cR_2(\mathbf{x}_1,\mathbf{x}_2)\cR_2(\mathbf{x}_3,\mathbf{x}_4)\cQ^w_2(\mathbf{x}_1,\mathbf{x}_2)\cQ^w_2(\mathbf{x}_3,\mathbf{x}_4) \\\times\left[\left(x\bar{x} \right)^{-\frac{w}{4(1+w)}\left(1+w-\sigma_1\sigma_2\right)} \left(Y\bar{Y} \right)^{-\frac{ \g^2 \sigma_1 \sigma_2}{4(1+w)\left(1 - \g^2+w \right)}}-1  \right]
\end{multline}
We are now ready to present the most general non-zero, connected four-point functions: 
\begin{align}
   &\frac{ \left\langle \bar\eta^{1}(\mathbf{x}_1)\eta_{2}(\mathbf{x}_2)\bar\eta^1(\mathbf{x}_3)\eta_2(\mathbf{x}_4)\right\rangle_c}{\left\langle \bar\eta^{1}(\mathbf{x}_1)\eta_{2}(\mathbf{x}_2)\right\rangle\left\langle\bar\eta^1(\mathbf{x}_3)\eta_2(\mathbf{x}_4)\right\rangle}= -(x \bar x)^{-\frac{w^2}{4(1+w)}}{\left(Y \bar Y\right)^{-\frac{\g^2}{4(1+w)\left(1-\g^2+w\right)}}}\times\nonumber\\&\qquad\qquad\qquad\qquad\qquad\quad\left\lbrace\left[(x \bar x)^{\frac{w^2}{4(1+w)}}{\left(Y \bar Y\right)^{\frac{\g^2}{4(1+w)\left(1-\g^2+w\right)}}}-1\right]\right.\nonumber\\&\qquad\qquad\qquad\qquad\qquad\qquad\left.+\frac{1-\bar x}{\bar x}\left[\left((1-x)(1-\bar x)\right)^{\frac{w^2}{4(1+w)}}\left(\left(1-Y\right)\left(1-\bar Y\right)\right)^{\frac{\g^2}{4(1+w)\left(1-\g^2+w\right)}}-1\right]\right\rbrace~,\nonumber\\
    &\frac{ \left\langle \bar\eta^{2}(\mathbf{x}_1)\eta_{1}(\mathbf{x}_2)\bar\eta^2(\mathbf{x}_3)\eta_1(\mathbf{x}_4)\right\rangle_c}{\left\langle \bar\eta^{2}(\mathbf{x}_1)\eta_{1}(\mathbf{x}_2)\right\rangle\left\langle\bar\eta^2(\mathbf{x}_3)\eta_1(\mathbf{x}_4)\right\rangle}= -(x \bar x)^{-\frac{w^2}{4(1+w)}}{\left(Y \bar Y\right)^{-\frac{\g^2}{4(1+w)\left(1-\g^2+w\right)}}}\times\nonumber\\&\qquad\qquad\qquad\qquad\qquad\quad\left\lbrace\left[(x \bar x)^{\frac{w^2}{4(1+w)}}{\left(Y \bar Y\right)^{\frac{\g^2}{4(1+w)\left(1-\g^2+w\right)}}}-1\right]\right.\nonumber\\&\qquad\qquad\qquad\qquad\qquad\qquad\left.+\frac{1- x}{ x}\left[\left((1-x)(1-\bar x)\right)^{\frac{w^2}{4(1+w)}}\left(\left(1-Y\right)\left(1-\bar Y\right)\right)^{\frac{\g^2}{4(1+w)\left(1-\g^2+w\right)}}-1\right]\right\rbrace~,\nonumber\\
     &\frac{\left\langle \bar\eta^{1}(\mathbf{x}_1)\eta_{2}(\mathbf{x}_2)\bar\eta^2(\mathbf{x}_3)\eta_1(\mathbf{x}_4)\right\rangle_c}{\left\langle \bar\eta^{1}(\mathbf{x}_1)\eta_{2}(\mathbf{x}_2)\right\rangle\left\langle\bar\eta^2(\mathbf{x}_3)\eta_1(\mathbf{x}_4)\right\rangle}=\frac{\left\langle \bar\eta^{2}(\mathbf{x}_1)\eta_{1}(\mathbf{x}_2)\bar\eta^1(\mathbf{x}_3)\eta_2(\mathbf{x}_4)\right\rangle_c}{\left\langle \bar\eta^{2}(\mathbf{x}_1)\eta_{1}(\mathbf{x}_2)\right\rangle\left\langle\bar\eta^1(\mathbf{x}_3)\eta_2(\mathbf{x}_4)\right\rangle}\nonumber\\&\qquad\qquad\qquad\qquad\qquad\qquad\qquad\qquad\qquad=\left\lbrace(x \bar x)^{-\frac{w(2+w)}{4(1+w)}}\left(Y \bar Y\right)^{\frac{\g^2}{4(1+w)\left(1-\g^2+w\right)}}-1\right\rbrace~.\label{eq:etapsithirring}
\end{align}
These match all the previous cases. We reproduce the Schwinger-Thirring model results by taking $w\to0$ and we match the pure Thirring answers by taking $\g\to0$. Again,
for completeness, we present the answers with the disconnected parts added back in, simplify greatly: 
\begin{align}
   \frac{ \left\langle \bar\eta^{1}(\mathbf{x}_1)\eta_{2}(\mathbf{x}_2)\bar\eta^1(\mathbf{x}_3)\eta_2(\mathbf{x}_4)\right\rangle}{\left\langle \bar\eta^{1}(\mathbf{x}_1)\eta_{2}(\mathbf{x}_2)\right\rangle\left\langle\bar\eta^1(\mathbf{x}_3)\eta_2(\mathbf{x}_4)\right\rangle}=& 
   \frac{1}{\bar{x}}(x \bar x)^{-\frac{w^2}{4(1+w)}}{\left(Y \bar Y\right)^{-\frac{\g^2}{4(1+w)\left(1-\g^2+w\right)}}}~,\nonumber\\
   \frac{ \left\langle \bar\eta^{2}(\mathbf{x}_1)\eta_{1}(\mathbf{x}_2)\bar\eta^2(\mathbf{x}_3)\eta_1(\mathbf{x}_4)\right\rangle}{\left\langle \bar\eta^{2}(\mathbf{x}_1)\eta_{1}(\mathbf{x}_2)\right\rangle\left\langle\bar\eta^2(\mathbf{x}_3)\eta_1(\mathbf{x}_4)\right\rangle}=& \frac{1}{{x}}(x \bar x)^{-\frac{w^2}{4(1+w)}}{\left(Y \bar Y\right)^{-\frac{\g^2}{4(1+w)\left(1-\g^2+w\right)}}}~,\nonumber\\
     \frac{\left\langle \bar\eta^{1}(\mathbf{x}_1)\eta_{2}(\mathbf{x}_2)\bar\eta^2(\mathbf{x}_3)\eta_1(\mathbf{x}_4)\right\rangle}{\left\langle \bar\eta^{1}(\mathbf{x}_1)\eta_{2}(\mathbf{x}_2)\right\rangle\left\langle\bar\eta^2(\mathbf{x}_3)\eta_1(\mathbf{x}_4)\right\rangle}=&\frac{\left\langle \bar\eta^{2}(\mathbf{x}_1)\eta_{1}(\mathbf{x}_2)\bar\eta^1(\mathbf{x}_3)\eta_2(\mathbf{x}_4)\right\rangle}{\left\langle \bar\eta^{2}(\mathbf{x}_1)\eta_{1}(\mathbf{x}_2)\right\rangle\left\langle\bar\eta^1(\mathbf{x}_3)\eta_2(\mathbf{x}_4)\right\rangle}= (x \bar x)^{-\frac{w(2+w)}{4(1+w)}}\left(Y \bar Y\right)^{\frac{\g^2}{4(1+w)\left(1-\g^2+w\right)}}~.
\end{align}

%%%%%%%%%%%%%%%%%%%%%%%%%%%%%%%%%%%%%%%%%%%%%%%%%%%%%%%%%%%%%%%%%
\section{Regularization of vertex operators}\label{app:regularization}
%%%%%%%%%%%%%%%%%%%%%%%%%%%%%%%%%%%%%%%%%%%%%%%%%%%%%%%%%%%%%%%%%
Our task is to tame the ultraviolet divergences that appear in the correlation functions of various vertex operators, e.g. 
\begin{equation}
e^{a\,\alpha(\mathbf{x})}~,\qquad\qquad e^{b\,\varphi(\mathbf{x})}~,\qquad\qquad e^{c B'(\mathbf{x})}
\end{equation}
where $a,b,c\in\mathbb{R}$ are arbitrary coefficients we allow in the exponent. The ultraviolet divergences ultimately stem from the fact that we are exponentiating a local operator. 

To deal with the divergences, following \citep{Aguilera-Damia:2026dbk}, we will smear each local operator over a finite region $\epsilon$ and take the size of this region to zero at the end of the calculation. Let us define a sequence of non-negative real-valued functions $f_{\mathbf{x}}^\epsilon(\mathbf{w})$ centered around the point $\mathbf{x}\in S^2$ labeled by a small parameter $\epsilon$. We will take these functions to obey 
\begin{equation}
    \int_{S^2}\dd^2 w \sqrt{g} f_{\mathbf{x}}^\epsilon(\mathbf{w}) = 1\, , \qquad\qquad\int_{S^2} \dd^2w \sqrt{g} \left( f_{\mathbf{x}}^\epsilon (\mathbf{w})\right)^2 < \infty \, ,
    \label{Eq:Smearing}
\end{equation}
for $\epsilon >0$, and we will furthermore demand:  
\begin{equation}
    \lim_{\epsilon \to 0} f_{\mathbf{x}}^\epsilon(\mathbf{w}) = \frac{\delta(\mathbf{x}-\mathbf{w})}{\sqrt{g}} \, .
\end{equation}
To regularize, we will replace every vertex operator as follows
\begin{align}
&e^{a\,\alpha(\mathbf{x})}\rightarrow\mathcal{\cN}_{\alpha}^a\, e^{ a\int_{S^2}\dd^2 z \sqrt{g} \,f_\mathbf{x}^\epsilon(\mathbf{z})\, \alpha(\mathbf{z})} ~, \\&e^{b\,\varphi(\mathbf{x})}\rightarrow\mathcal{\cN}_{\varphi}^b\, e^{ b \int_{S^2}\dd^2 z \sqrt{g} \,f_\mathbf{x}^\epsilon(\mathbf{z})\, \varphi(\mathbf{z})} ~, \\&e^{c\, B'(\mathbf{x})}\rightarrow \mathcal{\cN}_{B'}^c\, e^{ c \int_{S^2}\dd^2 z \sqrt{g} \,f_\mathbf{x}^\epsilon(\mathbf{z})\, B'(\mathbf{z})} ~,
\end{align}
and we must tune the coefficients such that they minimally remove divergences without introducing any unnecessary coupling dependence. 
We now announce our choice without justification, but will demonstrate that it leads to finite correlation functions: 
\begin{align}
&\mathcal{\cN}_{\alpha}^a=e^{-\frac{a^2}{2}\int_{S^2\times S^2}\dd^2 w\,\dd^2 z \sqrt{g_w}\sqrt{g_z}f_{\mathbf{x}}(\mathbf{w})G^{\alpha}(\mathbf{w},\mathbf{z})f_{\mathbf{x}}(\mathbf{z})} ~, \\&\mathcal{\cN}_{\varphi}^b=e^{-\frac{b^2}{2}\int_{S^2\times S^2}\dd^2 w\,\dd^2 z \sqrt{g_w}\sqrt{g_z}f_{\mathbf{x}}(\mathbf{w})G^{\varphi}(\mathbf{w},\mathbf{z})f_{\mathbf{x}}(\mathbf{z})}  ~, \\& \mathcal{\cN}_{B'}^c=e^{-\frac{c^2}{2}\int_{S^2\times S^2}\dd^2 w\,\dd^2 z \sqrt{g_w}\sqrt{g_z}f_{\mathbf{x}}(\mathbf{w})G^{\Delta=0}_{B'}(\mathbf{w},\mathbf{z})f_{\mathbf{x}}(\mathbf{z})} ~.
\end{align}
Perhaps the only surprise in the above expressions is the appearance of $G^{\Delta=0}_{B'}$ rather than $G^{\Delta}_{B'}$. This choice is made because $G^{\Delta=0}_{B'}$ is sufficient to cancel the divergence without introducing any additional dependence on the gauge coupling $q$ through \eqref{eq:deltadef}. Note that although these expressions look like they depend on the central point $\mathbf{x}$, this is not the case. 

Let us present an example. To compute the two-point correlator in the Schwinger-Thirring model, we must compute: 
\begin{multline}
    \Big\langle  e^{i\sigma\frac{\g}{2}\left(B'(\mathbf{x})-B'(\mathbf{y})\right)}\Big\rangle_{\rm reg.}=\lim_{\epsilon\to0}e^{-W_{\rm ST}[0,0]}\mathcal{\cN}_{B'}^{\frac{i\sigma\g}{2}}\mathcal{\cN}_{B'}^{\frac{-i\sigma\g}{2}}\\\times\int D B'  e^{-\int_{S^2} \dd^2 w \sqrt{g} \left[ \frac{1-\g^2}{8\pi}  B'\left(-\nabla^2+\Delta(1-\Delta)\right) B' \right]+\int_{S^2} \dd^2 w \sqrt{g} \left[ B'(\mathbf{w})J_{\rm reg.}(\mathbf{w)} \right]}~,\label{eq:regcorr}
\end{multline}
where 
\begin{equation}
    J_{\rm reg}(\mathbf{w})\equiv i \sigma \frac{\g}{2}\left[f_{\mathbf{x}}^\epsilon(\mathbf{w})-f_{\mathbf{y}}^\epsilon(\mathbf{w})\right]~.
\end{equation}
With this choice we find, after some algebra:
\begin{equation}
  \Big\langle  e^{i\sigma\frac{\g}{2}\left(B'(\mathbf{x})-B'(\mathbf{y})\right)}\Big\rangle_{\rm reg.}=e^{\frac{\g^2}{4\left(1-\g^2\right)}\left(\psi(\Delta)+\psi(1-\Delta)+2\gamma_E-1\right)}e^{\frac{\pi\g^2}{1-\g^2}\cG^\Delta(\mathbf{x},\mathbf{y})}~.
\end{equation}
This expression satisfies all the necessary consistency checks. It is finite as $\g\rightarrow 0$ and $\Delta\rightarrow0$ and depends on the coordinate-invariant distance $u_{\mathbf{x}\mathbf{y}}^E$ in the appropriate way.

\bibliographystyle{utphys2}
\bibliography{refs.bib}

\end{document}